\documentclass[reqno,a4paper]{amsart}

\usepackage[
  backend=biber,
  style=numeric-comp,
  sorting=nty,
  sortcites=true,
  doi=false,
  url=false,
  giveninits=true
]{biblatex}
\renewbibmacro{in:}{}
\usepackage{amsmath}
\usepackage{amsthm}
\usepackage{amssymb}
\usepackage[hidelinks]{hyperref}
\hypersetup{
  pdftitle={A Connection Formula for a Symmetric
  Solution of q-Painlev\'e IV by Isomonodromic Deformation},
  pdfauthor={Joshua Holroyd}
}
\numberwithin{equation}{section}

\theoremstyle{plain}
\newtheorem{theorem}{Theorem}[section]
\newtheorem{lemma}[theorem]{Lemma}

\newtheorem{corollary}[theorem]{Corollary}
\theoremstyle{remark}
\newtheorem{remark}[theorem]{Remark}
\newtheorem*{remark*}{Remark}

\newcommand{\Cstar}{\mathbb{C}^{*}}

\newcommand{\qPIV}{q\text{-}\mathrm{P}_{\mathrm{IV}}}
\newcommand{\diag}{\operatorname{diag}}
\newcommand{\e}{\mathrm{e}}
\newcommand{\calA}{\mathcal{A}}
\newcommand{\calF}{\mathcal{F}}
\newcommand{\calM}{\mathcal{M}}
\newcommand{\Z}{\mathbb{Z}}
\newcommand{\CC}{\mathbb{C}}
\title[A Connection Formula for a Symmetric
  Solution of $\qPIV$]
  {A Connection Formula for a Symmetric
  Solution of $q$-Painlev\'e IV by Isomonodromic Deformation}
\author{Joshua Holroyd}
\date{\today}

\begin{document}

\begin{abstract}
We obtain a connection formula for a symmetric solution of the fourth \(q\)-Painlevé equation. For \(0<q<1\) and a specified positive parameter region, we provide the leading asymptotic constants of the transcendent at zero and infinity, via exactly solvable linear monodromy data at the reflection point. The constants are characterised by a uniquely solvable inverse problem; after an explicit rescaling, they define a real analytic diffeomorphism from the parameter region onto the positive quadrant.
\end{abstract}

\maketitle

\section{Introduction}\label{sec:intro}

A \emph{connection problem} for a Painlev\'e equation asks how prescribed initial conditions determine the free constants of local asymptotic expansions, typically near fixed singular points of the equation. In the differential setting, the method of \emph{isomonodromic deformation} answers such questions by means of an associated (\emph{spectral}) linear equation whose monodromy data remain fixed as the nonlinear solution evolves~\cite{FokasItsKapaevNovokshenov2006}. Computing these data in terms of the nonlinear asymptotic constants yields connection formulae. Examples include the work of Its and Kapaev on the second Painlev\'e equation~\cite{ItsKapaev1988} and Kapaev's connection formulae for degenerate asymptotic solutions of the fourth Painlev\'e equation~\cite{Kapaev1998}.

Symmetric solutions are invariant under a symmetry of the equation that acts on both the independent and dependent variables. At a fixed point of the symmetry, the spectral equation can sometimes be solved in classical special functions, even when the nonlinear solution is transcendental. For the fourth Painlev\'e equation, Kaneko computed the monodromy data of symmetric solutions~\cite{Kaneko2005} by reducing the associated linear problem to a Whittaker equation; see also~\cite{Kaneko2007}. Kitaev obtained connection formulae for symmetric solutions of the first and second Painlev\'e equations~\cite{KitaevSymmetric} by isomonodromic deformation.

The same connection problems arise for $q$-difference Painlev\'e equations. For a spectral matrix equation $Y(qz)=A(z)Y(z)$, the analogue of monodromy data is a connection matrix relating solution bases normalised near $z=0$ and $z=\infty$, as in the foundational work of Birkhoff and Carmichael~\cite{Birkhoff1913,Carmichael1912}. For the $q$-difference fourth Painlev\'e equation ($\qPIV$), Joshi and Roffelsen established a Riemann--Hilbert correspondence between nonlinear solutions and linear connection data under nonresonance hypotheses~\cite{JoshiRoffelsenRHP}. We use their explicit connection data for symmetric solutions~\cite{JoshiRoffelsenSymmetry} to determine the nonlinear asymptotic constants by isomonodromic deformation.

For nonzero complex parameters $a_0,a_1,a_2,q$ with $|q|<1$, we study the $q$-difference form of Painlev\'e IV given by
\begin{align}
 \label{eq:qpiv} \qPIV:\quad\frac{f_k(qt)}{a_ka_{k+1}f_{k+1}(t)} =\frac{1+a_{k+2}f_{k+2}(t)(1+a_kf_k(t))} {1+a_kf_k(t)(1+a_{k+1}f_{k+1}(t))}, \quad k\in\Z/3\Z,
\end{align}
subject to $a_0a_1a_2=q$ and $f_0(t)f_1(t)f_2(t)\equiv t^2$. We write $\boldsymbol a=(a_0,a_1)$ with $a_2=q/(a_0a_1)$ and fix $p$ such that $p^3=q$. Consider the discrete orbit $t=t_m=iq^m$ for $m\in\Z$.

The involution $t\mapsto-1/t$, $f_k\mapsto1/f_k$ preserves \eqref{eq:qpiv} and fixes the \emph{reflection point} $t_0=i$ on this orbit. A solution invariant under this involution is called \emph{symmetric} and satisfies $f_k(iq^m)f_k(i/q^m)=1$ wherever both values are finite. At the reflection point, symmetry forces $f_k(i)=\pm1$, and the product constraint yields four initial triples, each determining a symmetric solution~\cite[Lemma~2.2]{JoshiRoffelsenSymmetry}. Their linear connection data at $t=i$ are evaluated in~\cite[Theorem~4.1]{JoshiRoffelsenSymmetry} using Jackson's $q$-Bessel functions of the second kind. Throughout this paper, we set $f_k(i)=-1$ for each $k$.

Our final connection formula concerns real $0<q<1$ and $p=q^{1/3}>0$, and the positive parameter region
\begin{align*}
 \mathcal S:=\bigl\{\boldsymbol a\in(0,1)^2\,:\,a_0a_1>q\bigr\},
\end{align*}
where equivalently, all three parameters satisfy $q<a_k<1$. For $\boldsymbol a\in\mathcal S$, we establish the asymptotic regime
\begin{align}
 \label{eq:NonlinAsymptotics} (f_0,f_1,f_2)(iq^{3N+j})=-p^{2(3N+j)}\bigl\{(u_j,v_j,1/(u_jv_j))+\mathcal O(q^{2N})\bigr\}, \quad N\to\infty,
\end{align}
where $j\in\{0,1,2\}$ and $u_j,v_j>0$; we refer to these as the \emph{nonlinear asymptotic constants}. The recurrence \eqref{eq:qpiv} determines all $u_j,v_j$ from the pair $(u_0,v_0)$. A useful reference point is the explicit symmetric solution~\cite[Section~5.1]{JoshiRoffelsenSymmetry}
\begin{align}
 \label{eq:rational-point} a_0=a_1=a_2=p,\qquad f_k(iq^m)=-p^{2m},\qquad k\in\Z/3\Z,\qquad m\in\Z.
\end{align}
This solution is polynomial in the chosen cube-root variable $t^{1/3}=-ip^m$ and has $u_j=v_j=1$ for each $j$: we call it the \emph{rational reference solution}.

Isomonodromic deformation allows us to match the connection data computed at $t=i$ (\emph{reflection data}) to those of a limiting spectral equation as $t\to0$, after the appropriate rescaling. For fixed $\boldsymbol a$, this limiting equation is defined for candidate nonzero asymptotic constants $(u,v)$; the \emph{connection map} assigns to $(u,v)$ its connection coefficients up to a common nonzero scalar factor. We evaluate the map by a convergent matrix product and prove its injectivity for nonzero complex inputs. After a parameter-dependent normalisation, we determine its positive real image explicitly for $0<q<1$. Inverting the map at the normalised reflection data gives the desired connection formula.

Our principal result, Theorem~\ref{thm:positive-connection}, determines $(u_0,v_0)$ for every $\boldsymbol a\in\mathcal S$ as the unique solution of this inverse problem; symmetry then also gives the leading asymptotics as $t\to\infty$. For fixed $q$, Corollary~\ref{cor:reflection-target-image} further shows that, after an explicit parameter-dependent rescaling, these constants define a real analytic diffeomorphism from $\mathcal S$ onto $(0,\infty)^2$.

Regarding related work on $q$-Painlev\'e equations: The generic nonlinear connection problem for $q$-Painlev\'e VI using its Riemann--Hilbert correspondence and an associated Segre surface is solved in~\cite{Roffelsen2024}. Fredholm determinant representations and connection formulae for the general $q$-Painlev\'e III$_3$ tau functions are derived in~\cite{Gavrylenko2025}. The linear connection matrix associated with $q$-Painlev\'e III is expressed as a product of connection matrices for confluent $q$-hypergeometric equations in~\cite{Ohyama2026}.

\subsection{Outline of the paper}
Section~\ref{sec:framework} establishes the asymptotic form \eqref{eq:NonlinAsymptotics} for $\boldsymbol a\in\mathcal S$ and introduces the reflection data and their time evolution. Section~\ref{sec:inner} constructs solutions of the limiting spectral equation by convergent series and matches resulting connection coefficients with reflection data. Section~\ref{sec:cyclic-structure} normalises the connection map and uses cyclic symmetry to evaluate it by a convergent matrix product. Section~\ref{sec:inverse} proves that distinct nonzero complex pairs $(u,v)$ give distinct connection data and states the resulting criterion for unique recovery of the constants. Section~\ref{sec:positive-connection} determines exactly which connection data arise from positive pairs and obtains the connection formula for $\boldsymbol a\in\mathcal S$.

Appendix~\ref{app:theta-matching} supplies necessary $q$-theta function identities, including explicit evaluation of reflection data in our given normalisation. Appendix~\ref{app:inverse-supplement} contains core proofs regarding the analytic properties of the connection map. Appendix~\ref{app:rational-reference} evaluates the connection data at the rational reference solution, then deduces the first-order variation of $(u_0,v_0)$ near the point $\boldsymbol{a}^*=(p,p)$.

\subsection{Notation and \texorpdfstring{$q$}{q}-series}\label{sec:notation}
Write $\Cstar:=\CC\setminus\{0\}$ and $\omega=\e^{2\pi i/3}$. For $q\in\Cstar$ with $|q|<1$, define the $q$-Pochhammer symbol
\begin{align*}
 (z;q)_n=\prod_{j=0}^{n-1}(1-zq^j),\qquad (z;q)_0=1,\qquad z\in\mathbb{C},
\end{align*}
extending to the infinite product $(z;q)_\infty$, and we define the $q$-theta function
\begin{align*}
 \theta_q(z)=(z;q)_\infty(q/z;q)_\infty,\qquad z\in\Cstar,
\end{align*}
satisfying $\theta_q(qz)=-\theta_q(z)/z$ as a holomorphic function on $\Cstar$. Jacobi's triple-product identity gives its Laurent expansion:
\begin{align}
 \label{eq:jacobi-triple-product} (q;q)_\infty\theta_q(z)=\sum_{n\in\Z}(-1)^nq^{n(n-1)/2}z^n,\qquad z\in\Cstar.
\end{align}
We also use the $q$-binomial theorem:
\begin{align}
 \label{eq:q-binomial} \sum_{n=0}^\infty\frac{(\alpha;q)_n}{(q;q)_n}z^n=\frac{(\alpha z;q)_\infty}{(z;q)_\infty},\qquad \alpha\in\CC,\qquad |z|<1.
\end{align}
Both series converge absolutely and locally uniformly in their stated $z$-domains.

For an integer $n\ge1$ and $\alpha\in\Cstar$, let
\begin{align*}
 V_n(\alpha)=\{F\text{ holomorphic on }\Cstar:F(qz)=\alpha F(z)/z^n\}.
\end{align*}
This is a complex vector space of dimension $n$~\cite[Section~5.1]{JoshiRoffelsenRHP}.

We define the Pauli matrices
\begin{align*}
 \sigma_1=\begin{pmatrix}0&1\\1&0\end{pmatrix},\qquad \sigma_2=\begin{pmatrix}0&-i\\i&0\end{pmatrix},\qquad \sigma_3=\begin{pmatrix}1&0\\0&-1\end{pmatrix},
\end{align*}
and basis vectors $e_j=(\delta_{j1},\delta_{j2})^{\mathsf T}$, $j\in\{1,2\}$. The notation $[z^n]F(z)$ denotes the coefficient of $z^n$ in the Laurent expansion of $F$.

\section{Symmetric solutions and reflection data}\label{sec:framework}

We consider admissible parameters $\boldsymbol{a}$ for the nonlinear asymptotic regime \eqref{eq:NonlinAsymptotics}; we show in Theorem~\ref{thm:positive-cycle} that their set is open and contains $\mathcal S$. We then introduce the associated spectral system, the explicit reflection data and their time evolution.

\subsection{Nonlinear asymptotics}\label{sec:nonlinear}
To describe the limit $t\to0$, we transform variables
\begin{align*}
 \epsilon\equiv\epsilon(t_m)=-ip^m,\qquad f_k(t)=\epsilon(t)^2h_k(t),
\end{align*}
so that $\epsilon^3=t$ and $\epsilon(qt)=p\epsilon(t)$, and the transformed solution has $h_0h_1h_2=1$ for all $t$ and $h_k(i)=1$ for each $k$. Furthermore, letting
\begin{align*}
 H_k(t)=1+a_k\epsilon(t)^2h_k(t)(1+a_{k+1}\epsilon(t)^2h_{k+1}(t)),
\end{align*}
\eqref{eq:qpiv} becomes
\begin{align}
 \label{eq:normalised-step} h_k(qt)=ph_{k+1}(t)H_{k+2}(t)/(a_{k+2}H_k(t)).
\end{align}

Suppose that $h_0$ and $h_1$ have finite, nonzero limits along $m=3N$. We call this the \emph{zero-phase} subsequence; with phase $j$ referring to $m=3N+j$. The normalised step \eqref{eq:normalised-step} then gives limits in all three phases, defined:
\begin{align}
 \label{eq:finite-cycle} u_j:=\lim_{N\to\infty}h_0(iq^{3N+j}),\qquad v_j:=\lim_{N\to\infty}h_1(iq^{3N+j}),
\end{align}
where $u_j,v_j\in\Cstar$, $j\in\{0,1,2\}$, with subscripts extended periodically modulo three. Then $h_2(iq^{3N+j})\to1/(u_jv_j)$, and the limiting recurrence is
\begin{align}
 \label{eq:cycle-map} u_{j+1}=pv_j/a_2,\qquad v_{j+1}=p/(a_0u_jv_j),
\end{align}
so all phase limits are determined by $(u_0,v_0)$.

We call $\boldsymbol a\in(\Cstar)^2$ \emph{admissible} if: $\pm a_k\notin q^{\Z}$ for every $k$, the symmetric solution has finite nonzero $f_k(t_m),H_k(t_m)$ for every $m\ge0$, and the limits \eqref{eq:finite-cycle} exist. Let $\mathcal X\subset(\Cstar)^2$ denote the full set of admissible parameters. By reflection, an admissible solution is finite and nonzero on the whole orbit $iq^{\Z}$.

\begin{theorem}[Admissible parameters]\label{thm:positive-cycle}
For fixed $0<|p|<1$, the set $\mathcal X$ is open in $(\Cstar)^2$. If $0<p<1$, then $\mathcal S\subset\mathcal X$.
\end{theorem}

\begin{proof}
See Appendix~\ref{app:admissible-parameters}.
\end{proof}

For $\boldsymbol a\in\mathcal X$, the proof of Theorem \ref{thm:positive-cycle} also gives, as $N\to\infty$,
\begin{align}
 \label{eq:positive-cycle-rate} (h_0,h_1,h_2)(iq^{3N+j}) =(u_j,v_j,1/(u_jv_j))+\mathcal O(q^{2N}),\qquad j\in\{0,1,2\},
\end{align}
uniformly on compact subsets of $\mathcal X$, with the error understood componentwise. For $\boldsymbol a\in\mathcal S$, all $u_j,v_j$ and $H_k(t_m)$ are positive for all $m\ge0$.

\subsection{Spectral equation and connection data}\label{sec:spectral}
The Lax pair of \cite[Section~3.1]{JoshiRoffelsenSymmetry} associates a solution of $\qPIV$ with a linear equation in the spectral variable $z$:
\begin{align*}
 Y(qz,t)=A(z,t)Y(z,t),\qquad A=D A_2A_0A_1D^{-1},\qquad D=\diag(\rho,1),
\end{align*}
where
\begin{align*}
 A_k(z,t)= \begin{pmatrix}\alpha_kz/g_k(t)&1\\-1&\alpha_kg_k(t)z\end{pmatrix},\qquad (\alpha_0,\alpha_1,\alpha_2)=(-i a_0a_2,-i a_0,-i q),
\end{align*}
and $g_k=f_k/t$. Note here that $\boldsymbol{a}\in\mathcal X$ provides the necessary nonresonance and nonvanishing conditions for all $t\in iq^\mathbb{Z}$.

We define the normalised factors $\Phi_0,\Phi_\infty$ of the spectral fundamental solutions, as in \cite[Lemmas~3.2--3.3]{JoshiRoffelsenRHP} and \cite[Lemmas~3.2--3.3]{JoshiRoffelsenSymmetry}. They are holomorphic near zero and infinity, respectively. Multiplying their columns by scalar solutions of first-order $q$-difference equations yields fundamental solutions of the equation $Y(qz)=A(z)Y(z)$. The factors satisfy
\begin{align*}
 \Phi_0(qz,t)&=-iA(z,t)\Phi_0(z,t)\sigma_3,\quad\Phi_\infty(qz,t)=\frac{a_1}{ia_0q^2z^3}A(z,t)\Phi_\infty(z,t)\diag(1/t,t),
\end{align*}
and are uniquely determined by the analytic normalisations $\Phi_\infty=I+\mathcal O(1/z)$ as $z\to\infty$, and 
\begin{align*}
 \Phi_0(z,t)=d(t)D(t)M+\mathcal O(z),\qquad M=\begin{pmatrix} i&-i\\1&1 \end{pmatrix},\qquad z\to0.
\end{align*}
We call factors with these specified equations and normalisations \emph{canonical}. Choose $d(i)=i$ and $\rho(i)=1$, as in \cite[Theorem~4.1]{JoshiRoffelsenSymmetry}, and extend them by
\begin{align}
 \label{eq:d-step} \frac{d(qt)}{d(t)} =\frac{1-q\epsilon(t)^6}{\epsilon(t)h_0(t)h_1(t)H_1(t)},\qquad \frac{\rho(qt)}{\rho(t)}=-\frac{d(t)^2}{d(qt)^2}.
\end{align}
These are the auxiliary compatibility equations as in \cite[Eqs.~(3.5), (3.14)]{JoshiRoffelsenSymmetry}; numerators and denominators above are nonzero on $iq^{\mathbb Z}$.

In the convention of \cite[Eq.~(3.12)]{JoshiRoffelsenSymmetry}, the connection matrix is then
\begin{align*}
 \mathcal C(z,t)=\Phi_0(z,t)^{-1}\Phi_\infty(z,t) =\begin{pmatrix} \mathcal C_1(z,t)&\mathcal C_2(z,t)\\ -\mathcal C_1(-z,t)&\mathcal C_2(-z,t) \end{pmatrix},
\end{align*}
which is holomorphic on $\Cstar$. The spectral equations and time compatibility give
\begin{align}
 \label{eq:time-law} \mathcal C_2(qz,t)=a_1t\,\mathcal C_2(z,t)/(a_0q^2z^3),\qquad \mathcal C_2(z,qt)=z\,\mathcal C_2(z,t);
\end{align}
see \cite[Lemma~3.4]{JoshiRoffelsenRHP} and \cite[Eq.~(3.13)]{JoshiRoffelsenSymmetry}. The latter of these identities describes how the connection data evolve under the isomonodromic step $t\mapsto qt$.

The spectral relation in \eqref{eq:time-law} places $\mathcal C_2(\cdot,t)$ in $V_3(a_1t/(a_0q^2))$. To use a basis independent of $t$, let $z=\epsilon(t)\lambda$. Since $\epsilon(t)^3=t$, the function $\mathcal C_2(\epsilon(t)\lambda,t)$ belongs to the fixed space $V_3(a_1/(a_0q^2))$. We choose its basis
\begin{align}
 \label{eq:theta-basis} \Theta_j(\lambda):=\lambda^{2-j}\theta_{q^3}(-a_0q^{4-j}\lambda^3/a_1), \qquad j\in\{0,1,2\}.
\end{align}
Each basis function satisfies $\Theta_j(q\lambda)=a_1\Theta_j(\lambda)/(a_0q^2\lambda^3)$. Their Laurent series have powers in the distinct classes $2-j+3\Z$, so they are linearly independent: every function in this space has a unique expansion in the $\Theta_j$.

\subsection{Time evolution and gauge asymptotics}
Expanding in the basis \eqref{eq:theta-basis} and applying the time evolution in \eqref{eq:time-law} gives a scalar function $R(t)$ such that
\begin{align}
 \label{eq:full-C2} \mathcal C_2(z,t)&=\sum_{j=0}^2\epsilon(t)^{2-j}R(q^jt) \Theta_j(z/\epsilon(t)),\qquad R(q^3t)=a_1tR(t)/(a_0q).
\end{align}
To see this, write the coefficients of $\epsilon(t)^{2-j}\Theta_j(z/\epsilon(t))$ initially as $r_j(t)$. Substituting the shift identities \eqref{eq:time-law} and comparing coefficients in the $\Theta_j$ basis then gives
\begin{align*}
 r_0(qt)=r_1(t),\qquad r_1(qt)=r_2(t),\qquad r_2(qt)=a_1t\,r_0(t)/(a_0q).
\end{align*}
Taking $R=r_0$ yields both formulas of \eqref{eq:full-C2}.

Considering zero-phase time $t=i q^{3N}$, let
\begin{align*}
 \mu_N=(-ia_0q^2/a_1)^Nq^{-3N(N+1)/2},
\end{align*}
and set $R_j=R(iq^j)$ for $j\in\{0,1,2\}$. The iteration law in \eqref{eq:full-C2} then gives
\begin{align}
 \label{eq:R-time} \epsilon(t)^{2-j}R(q^jt)\mu_N=-i^jR_j,\qquad j\in\{0,1,2\}.
\end{align}

The triple $(R_0,R_1,R_2)$ determines $\mathcal C_2(z,i)$ through \eqref{eq:full-C2}, so we call it the \emph{reflection data}; Corollary~\ref{prop:reflection-coefficients} evaluates it explicitly using \cite[Theorem~4.1]{JoshiRoffelsenSymmetry}.

\begin{lemma}[Gauge asymptotics]\label{prop:gauge-asymptotics}
Let $\boldsymbol a\in\mathcal X$. There is a constant $d_0\in\Cstar$ with
\begin{align}
 \label{eq:d-asymptotic} d(iq^{3N})=d_0\mu_N\bigl(1+\mathcal O(q^{2N})\bigr),\qquad N\to\infty.
\end{align}
\end{lemma}

\begin{proof}
By \eqref{eq:positive-cycle-rate}, $H_k(iq^{3N+j})=1+\mathcal O(q^{2N})$. For $t=iq^{3N}$, \eqref{eq:cycle-map} gives $\prod_{j}u_jv_j=a_1/a_0$. Together with $\prod_{j}\epsilon(q^jt)=qt$, three steps of \eqref{eq:d-step} yield
\begin{align*}
 d(q^3t)/d(t)=\frac{a_0}{a_1qt}\bigl(1+\mathcal O(q^{2N})\bigr) =\frac{\mu_{N+1}}{\mu_N}\bigl(1+\mathcal O(q^{2N})\bigr).
\end{align*}
Consequently, $d(iq^{3N})/\mu_N$ is a nonzero initial value times a product of nonzero factors $1+\mathcal O(q^{2N})$. The product converges to a nonzero $d_0$, with tail $1+\mathcal O(q^{2N})$, proving \eqref{eq:d-asymptotic}.
\end{proof}

\subsection{Phase limits and Fourier coordinates}
To remove the leading time dependence of $R$, define
\begin{align}
 \label{eq:raw-R-weight} \mathcal Y(t)=\gamma d(t)\epsilon(t)^2\sqrt{a_1/(qh_1(t))}R(t),\qquad \gamma:=-(i/a_0)(-1;q^3)_\infty.
\end{align}
Choose local holomorphic square roots near the nonzero phase limits in \eqref{eq:cycle-map}, with the compatibility $\sqrt{a_1/(qv_0)}\sqrt{a_1/(qv_1)}=(u_0/p)\sqrt{a_1/(qv_2)}$. At the rational reference, take each of these roots to be $1/p$; on $\mathcal S$, take positive roots.

\begin{corollary}[Phase limits and Fourier profile]\label{prop:cycle-coordinates}
Let $\boldsymbol a\in\mathcal X$. There are constants $\mathcal Y_0,\mathcal Y_1,\mathcal Y_2$ such that
\begin{align*}
 \mathcal Y(iq^{3N+j})=\mathcal Y_j+\mathcal O(q^{2N}),\qquad N\to\infty,\qquad j\in\{0,1,2\}.
\end{align*}
If $\mathcal Y_{\Sigma}:=\sum_{k}\mathcal Y_k\ne0$, there are unique $b_1,b_2\in\CC$ for which
\begin{align*}
 \mathcal Y(iq^{3N+j})/\mathcal Y_{\Sigma}=1/3+b_1\omega^j+b_2/\omega^{j}+\mathcal O(q^{2N}).
\end{align*}
\end{corollary}

\begin{proof}
Equation~\eqref{eq:positive-cycle-rate} gives $h_1(iq^{3N+j})=v_j+\mathcal O(q^{2N})$. Combining \eqref{eq:d-asymptotic} with zero, one and two steps of \eqref{eq:d-step} yields
\begin{align*}
 \frac{d(iq^{3N+j})\epsilon(iq^{3N+j})^2}{d_0\mu_Nq^{(2-j)N}} +\mathcal O(q^{2N})=\begin{cases} -1,&j=0,\\[2pt] -ip^2/(u_0v_0),&j=1,\\[2pt] p^4/(a_1v_0),&j=2. \end{cases}
\end{align*}
Substitution of \eqref{eq:R-time} in \eqref{eq:raw-R-weight} proves convergence, with
\begin{align}
 \label{eq:raw-weight-limits} \mathcal Y_0&=-\gamma d_0R_0\sqrt{\frac{a_1}{qv_0}},\quad \mathcal Y_1=-i\gamma d_0R_1\sqrt{\frac{a_0a_1}{u_0v_0}},\quad\mathcal Y_2=\frac{\gamma d_0R_2}{v_0}\sqrt{\frac{a_0q}{u_0}}.
\end{align}
Here $v_1=p/(a_0u_0v_0)$ and $v_2=p^2u_0/(a_0a_1)$ by \eqref{eq:cycle-map}. When the sum of the limits is nonzero, finite Fourier inversion of $\mathcal Y_j/\mathcal Y_{\Sigma}$, which sums to one over $j$, gives the second assertion and uniqueness.
\end{proof}

When $\mathcal Y_{\Sigma}\ne0$, we define the normalised weights
\begin{align}
 \label{eq:b-reconstruction} y_j:=\mathcal Y_j/\mathcal Y_{\Sigma} =1/3+b_1\omega^j+b_2/\omega^{j},\qquad j\in\{0,1,2\},
\end{align}
equivalently $b_k=(1/3)\sum_{j}y_j/\omega^{kj}$, $k\in\{1,2\}$. If $R_0R_1R_2\ne0$, every $\mathcal Y_j$ is nonzero and \eqref{eq:raw-weight-limits} yields the conversions
\begin{align*}
 u_0&=-a_0q\left(\frac{R_1\mathcal Y_0}{R_0\mathcal Y_1}\right)^2,\quad v_0=-\frac q{a_1}\left(\frac{R_2\mathcal Y_1}{R_1\mathcal Y_2}\right)^2,\quad d_0=\frac{a_0q}{a_1(-1;q^3)_\infty}\frac{R_2}{R_0R_1} \frac{\mathcal Y_0\mathcal Y_1}{\mathcal Y_2}.
\end{align*}

\section{Spectral rescaling and coefficient matching}\label{sec:inner}

The rescaling $z=\epsilon(t)\lambda$ gives a limiting spectral equation with independent parameters $(u,v)\in(\Cstar)^2$; Lemma~\ref{prop:direct-map} constructs its solutions by convergent series. For $\boldsymbol a\in\mathcal X$, Theorem~\ref{prop:column-limit} matches resulting connection coefficients at $(u,v)=(u_0,v_0)$ with the reflection data.

\subsection{The rescaled spectral equation}\label{sec:rescaled-equation}
On the scale $z=\epsilon(t)\lambda$, define the exact rescaled coefficient matrix and canonical solutions by
\begin{align*}
 \calA(\lambda,\epsilon)&=D(t)^{-1}A(\epsilon(t)\lambda,t)D(t),\\
 \Psi_0(\lambda,\epsilon)&=d(t)^{-1}D(t)^{-1}\Phi_0(\epsilon(t)\lambda,t),\\
 \Psi_\infty(\lambda,\epsilon)&=D(t)^{-1}\Phi_\infty(\epsilon(t)\lambda,t)e_2;
\end{align*}
only the second column of $\Phi_\infty$ is needed, since it determines $\mathcal C_2$.
Since $g_k=h_k/\epsilon$, the factors of $\calA$ are
\begin{align*}
 \calA(\lambda,\epsilon)=A_2(\epsilon\lambda,t)A_0(\epsilon\lambda,t)A_1(\epsilon\lambda,t),\qquad A_k(\epsilon\lambda,t)=\begin{pmatrix}\epsilon^2\alpha_k\lambda/h_k&1\\-1&\alpha_kh_k\lambda\end{pmatrix},
\end{align*}
and $\det\calA(\lambda,\epsilon)=\prod_{k}(1+\epsilon^2\alpha_k^2\lambda^2)$. Define the polynomial coefficients $P_j(\epsilon)$ by
\begin{align}
 \label{eq:PolyDependence} \calA(\lambda,\epsilon)=\sum_{j=0}^3P_j(\epsilon)\lambda^j,
\end{align}
where in particular, $P_0(\epsilon)=-i\sigma_2$ and $P_3(\epsilon)=(ia_0q^2/a_1)\diag(\epsilon^6,1)$. 
 
The rescaled canonical solutions satisfy
\begin{align}
 \Psi_0(q\lambda,\epsilon)&=-i\calA(\lambda,\epsilon)\Psi_0(\lambda,\epsilon)\sigma_3,\quad\Psi_\infty(q\lambda,\epsilon)=\frac{a_1}{ia_0q^2\lambda^3}\calA(\lambda,\epsilon)\Psi_\infty(\lambda,\epsilon),\label{eq:P}
\end{align}
with normalisations $\Psi_0(0,\epsilon)=M$ and $\Psi_\infty(\infty,\epsilon)=e_2$. The rescaling also gives the identity
\begin{align}
 \label{eq:rescaled-connection} \Psi_0(\lambda,\epsilon)^{-1}\Psi_\infty(\lambda,\epsilon) =d(t)\mathcal C(\epsilon(t)\lambda,t)e_2.
\end{align}

For the following spectral analysis, replace $(h_0,h_1,h_2)$ in the factorisation above by $(u,v,1/(uv))$, with $(u,v;\boldsymbol a)\in(\Cstar)^4$ and $\epsilon$ independent. We retain $\Psi_0,\Psi_\infty$ for the solutions of \eqref{eq:P} with the stated normalisations, constructed in Lemma~\ref{prop:direct-map}; their $(u,v;\boldsymbol a)$ arguments are usually suppressed. Substituting $(u,v,\epsilon)=(h_0(t),h_1(t),\epsilon(t))$ recovers the rescaled solutions along the nonlinear orbit.

We omit the $\epsilon$ argument to denote an object at $\epsilon=0$, e.g., $\mathcal A(\lambda,0)=\mathcal{A}(\lambda)$; Lemma~\ref{prop:direct-map} justifies passage to this limit. By setting
\begin{align*}
 \tilde u=\alpha_0u,\qquad \tilde v=\alpha_1v,\qquad \tilde w=\alpha_2/(uv),\qquad \tilde u\tilde v\tilde w=ia_0q^2/a_1,
\end{align*}
the limiting matrix $\mathcal A(\lambda)$ has the simple form
\begin{align}
 \label{eq:inner-matrix} \calA(\lambda;u,v,\boldsymbol a)=\begin{pmatrix} -\tilde u\lambda&-1+\tilde u\tilde v\lambda^2\\ 1-\tilde u\tilde w\lambda^2&-(\tilde v+\tilde w)\lambda+\tilde u\tilde v\tilde w\lambda^3 \end{pmatrix},\qquad |\mathcal{A}(\lambda)|=1.
\end{align}

\subsection{Convergent spectral solutions}\label{sec:convergent-series}
Let $\zeta=1/\lambda$ and introduce power series for the rescaled canonical solutions

\begin{align}
 \label{eq:direct-series} \Psi_0(\lambda,\epsilon)e_2&=\sum_{n\ge0}\Psi_0^{(n)}(\epsilon)\lambda^n,\qquad\Psi_\infty(\lambda,\epsilon)=\sum_{n\ge0}\Psi_\infty^{(n)}(\epsilon)\zeta^n,
\end{align}
with $\Psi_0^{(0)}(\epsilon)=(-i,1)^{\mathsf T}$ and $\Psi_\infty^{(0)}(\epsilon)=e_2$. The first column of $\Psi_0(\lambda,\epsilon)$ is recovered by $\Psi_0(\lambda,\epsilon)e_1=-\sigma_3\Psi_0(-\lambda,\epsilon)e_2$. Comparing coefficients in \eqref{eq:P} gives, for $n\ge1$, the recurrences
\begin{align}
 [q^nI-\sigma_2]\Psi_0^{(n)}(\epsilon) &=i\sum_{j=1}^{\min(3,n)}P_j(\epsilon)\Psi_0^{(n-j)}(\epsilon),\label{eq:direct-zero-recurrence}\\
 [I/q^n-\diag(\epsilon^6,1)]\Psi_\infty^{(n)}(\epsilon) &=\frac{a_1}{ia_0q^2}\sum_{j=1}^{\min(3,n)}P_{3-j}(\epsilon)\Psi_\infty^{(n-j)}(\epsilon).\label{eq:direct-infty-recurrence}
\end{align}
The left matrix factors above are invertible for all $n\ge1$ when $\epsilon$ is sufficiently small.

For the limiting solutions, let $\calF(\lambda;u,v,\boldsymbol a)$ be the first entry of $\Psi_0^{-1}\Psi_\infty$, and denote its theta coefficients by
\begin{align}
 \label{eq:theta-decomposition} \calF(\lambda)=\sum_{j=0}^2D_j(u,v;\boldsymbol a)\Theta_j(\lambda).
\end{align}

\begin{lemma}[Convergence and holomorphic dependence]\label{prop:direct-map}
Fix $0<|q|<1$ and a compact set $K\subset(\Cstar)^4$ of parameter points $(u,v;\boldsymbol a)$. For sufficiently small $\epsilon$, the series \eqref{eq:direct-series} define the unique solutions of \eqref{eq:P} with the stated normalisations. The origin series converges normally on a disc about $\lambda=0$ whose radius is independent of the parameter point in $K$ and of $\epsilon$; the infinity series converges locally normally on the whole $\zeta$-plane. Their coefficients and sums depend jointly holomorphically on the parameters and $\epsilon$ near $K\times\{0\}$.

After continuation by \eqref{eq:P}, as $\epsilon\to0$,
\begin{align*}
 \Psi_0(\lambda,\epsilon)\to\Psi_0(\lambda),\qquad \Psi_\infty(\lambda,\epsilon)\to\Psi_\infty(\lambda),
\end{align*}
uniformly for $\lambda$ in any compact subset of $\Cstar$ and $(u,v;\boldsymbol a)\in K$. For $\lambda\in\Cstar$, these limits satisfy $\det\Psi_0(\lambda)=2i$ and $\Psi_\infty(\lambda)\ne\boldsymbol0$. The connection function $\calF$ belongs to $V_3(a_1/(a_0q^2))$, and its coefficients $D_j$ in \eqref{eq:theta-decomposition} are holomorphic on $(\Cstar)^4$ with no common zero.
\end{lemma}

\begin{proof}
The matrices $P_j(\epsilon)$ in \eqref{eq:PolyDependence} are holomorphic, and the inverses of the left matrix factors in \eqref{eq:direct-zero-recurrence} and \eqref{eq:direct-infty-recurrence} are uniformly bounded for $n\ge1$ near $K\times\{0\}$. Induction gives holomorphic coefficients and a bound
\begin{align}
 \label{eq:direct-coefficient-bound} \|\Psi_0^{(n)}(\epsilon)\|+\|\Psi_\infty^{(n)}(\epsilon)\| \le c_1c_2^n.
\end{align}
Thus the recurrences construct unique holomorphic germs at the two normalisation points, with uniform positive radii of convergence.

To continue the germs, rearrange \eqref{eq:P} as
\begin{align*}
 \Psi_\infty(\lambda,\epsilon) &=\frac{a_1}{ia_0q^2}\sum_{j=0}^3P_j(\epsilon)(q\zeta)^{3-j}\Psi_\infty(\lambda/q,\epsilon),\quad\Psi_0(\lambda,\epsilon)=i\calA(\lambda,\epsilon)^{-1}\Psi_0(q\lambda,\epsilon)\sigma_3.
\end{align*}
The first formula has a polynomial multiplier in $\zeta$ and extends $\Psi_\infty$ jointly holomorphically to the whole $\zeta$-plane near $K\times\{0\}$. For the second, fix a compact $\Lambda\subset\CC$ and enclose it in a disc. Since $\det\calA(\lambda,\epsilon)\to1$ as $\epsilon\to0$, uniformly on that disc near $K$, $\calA(\lambda,\epsilon)^{-1}$ is holomorphic there for sufficiently small $\epsilon$. Finitely many iterations from the initial disc continue $\Psi_0(\lambda,\epsilon)$ jointly holomorphically to a neighbourhood of $\Lambda\times K\times\{0\}$. Furthermore, $\Psi_0$ is entire in $\lambda$ at $\epsilon=0$; Cauchy estimates give local normal convergence of the Taylor series on their holomorphic domains. Joint holomorphy of the continued solutions gives the stated convergence as $\epsilon\to0$, uniformly on compact spectral and parameter sets.

At $\epsilon=0$, taking determinants in \eqref{eq:P} gives $\det\Psi_0(q\lambda)=\det\Psi_0(\lambda)$; the value at zero therefore fixes $\det\Psi_0=2i$. By invertibility of $\calA$, any zero $\Psi_\infty=\boldsymbol{0}$ would propagate to $\lambda/q^n$, contradicting $\Psi_\infty(\infty)=e_2$.

We have $\Psi_0(-\lambda)=-\sigma_3\Psi_0(\lambda)\sigma_1$ and $\Psi_\infty(-\lambda)=-\sigma_3\Psi_\infty(\lambda)$; rescaled connection entries admit the same symmetry as $\mathcal C$, that is
\begin{align}
 \label{eq:F-connection} \Psi_0(\lambda)^{-1}\Psi_\infty(\lambda) =(\calF(\lambda),\,\calF(-\lambda))^{\mathsf T}.
\end{align}
The spectral equations give $\calF(q\lambda)=a_1\calF(\lambda)/(a_0q^2\lambda^3)$, so holomorphy places $\calF$ in the stated theta space. By \eqref{eq:theta-basis}, $D_j=(q^3;q^3)_\infty[\lambda^{2-j}]\calF(\lambda)$, and Laurent coefficient extraction preserves holomorphic dependence on the parameter. Finally, \eqref{eq:F-connection} and the nonvanishing of $\Psi_\infty$ exclude simultaneous zeros of $\calF(\lambda)$ and $\calF(-\lambda)$, and therefore a common zero of the $D_j$.
\end{proof}

\subsection{Matching with the reflection data}
Considering zero-phase time $t=i q^{3N}$, and thus $\epsilon=-i q^N$, we evaluate the limiting objects $\Psi_0,\Psi_\infty$ and $\calF$ at the nonlinear asymptotic constants $(u_0,v_0)$.

\begin{theorem}[Matching of connection coefficients]\label{prop:column-limit}
Let $\boldsymbol a\in\mathcal X$. Then
\begin{align*}
 d(t)\mathcal C_2(\epsilon(t)\lambda,t)\to\calF(\lambda),\qquad t=iq^{3N},\qquad N\to\infty,
\end{align*}
locally uniformly for $\lambda\in\Cstar$. It follows that the theta coefficients of \eqref{eq:theta-decomposition} satisfy
\begin{align}
 \label{eq:homogeneous-matching} D_j(u_0,v_0;\boldsymbol a)=-d_0i^jR_j,\qquad j\in\{0,1,2\}.
\end{align}
\end{theorem}

\begin{proof}
We consider the zero-phase limit $(h_0,h_1,\epsilon)\to(u_0,v_0,0)$. The convergence in Lemma~\ref{prop:direct-map} is uniform on compact parameter sets. Together with holomorphic dependence of the limiting solutions on $(u,v)$, this gives locally uniform convergence on $\Cstar$ after substituting $(u,v)=(h_0(t),h_1(t))$. Since $\det\Psi_0=2i$, the inverses converge locally uniformly as well. Taking the first entry in \eqref{eq:rescaled-connection} proves the connection limit.

Substituting $z=\epsilon(t)\lambda$ into \eqref{eq:full-C2} and using \eqref{eq:R-time} gives
\begin{align*}
 d(t)\mathcal C_2(\epsilon(t)\lambda,t)=-(d(t)/\mu_N)\sum_{j=0}^2i^jR_j\Theta_j(\lambda)\to-d_0\sum_{j=0}^2i^jR_j\Theta_j,\quad t=iq^{3N}\to0,
\end{align*}
where the limit follows by Lemma~\ref{prop:gauge-asymptotics}. This proves \eqref{eq:homogeneous-matching}.
\end{proof}

For fixed $\boldsymbol a$, on the chart $D_2(u,v;\boldsymbol a)\ne0$, define the \emph{connection map} by
\begin{align*}
 \calM(u,v;\boldsymbol a)=(\calM_1,\calM_2)=(D_1/p,D_0/q)/D_2.
\end{align*}
Here every $D_j$ is evaluated at $(u,v;\boldsymbol a)$. When $R_2\ne0$, eliminating $d_0$ from \eqref{eq:homogeneous-matching} gives explicit matching criteria
\begin{align}
 \label{eq:inverse-problem} \calM(u_0,v_0;\boldsymbol a)= -(iR_1/p,R_0/q)/R_2.
\end{align}
The connection problem has therefore been reduced to a pair of equations for the unknown pair $(u_0,v_0)$.

\section{Normalisation and evaluation of the connection map}\label{sec:cyclic-structure}

We remove the parameters $\boldsymbol{a}$ from the connection map by a change of variables and use cyclic symmetry to reorganise its series representation. Theorem~\ref{prop:product-D} gives a convergent matrix product for the connection coefficients $D_j$.

\subsection{Universal normalisation and cyclic covariance}\label{sec:universal-normalisation}

A hat denotes evaluation at $a_0=a_1=a_2=p$, with the inputs $u,v$ left arbitrary; for example, $\hat D_j(u,v)=D_j(u,v;(p,p))$. Choose $\sigma^3=a_0/a_1$ and introduce the scaled variables
\begin{align}
 \label{eq:universal-variables} U=pu/(a_1\sigma),\qquad V=a_0v/(p\sigma).
\end{align}
When the parameters vary, choose $\sigma$ locally holomorphically, with $\sigma=1$ at $a_0=a_1=p$; for positive parameters use the positive cube root. We identify the pair $(U,V)$ with the triple $\mathcal U=(U,V,1/(UV))$, and use either notation as the argument of a hatted function. Define likewise
\begin{align*}
 \hat{\calM}(\mathcal U)=(\hat D_1(\mathcal U)/p,\hat D_0(\mathcal U)/q)/\hat D_2(\mathcal U),
\end{align*}
given $\hat D_2\ne0$. Define the elementary matrix factor
\begin{align*}
 B(\xi):=\begin{pmatrix}0&1\\-1&-i\xi\end{pmatrix}.
\end{align*}

\begin{lemma}[Universal normalisation]\label{lem:universal-normalisation}
For every $(u,v;\boldsymbol a)\in(\Cstar)^4$ and $j\in\{0,1,2\}$, the change of variables \eqref{eq:universal-variables} gives
\begin{align}
 \label{eq:universal-D} \calA(\lambda;u,v,\boldsymbol a)&=\hat{\calA}(\sigma\lambda;\mathcal U)=B(q\sigma\lambda/(UV))B(p^2\sigma\lambda U)B(p\sigma\lambda V)\notag,\\
 D_j(u,v;\boldsymbol a)&=\sigma^{2-j}\hat D_j(\mathcal U).
\end{align}
On $\hat D_2\ne0$, the connection maps satisfy
\begin{align*}
 \calM(u,v;\boldsymbol a) =(\sigma\hat{\calM}_1(\mathcal U),\sigma^2\hat{\calM}_2(\mathcal U)).
\end{align*}
If also $R_2\ne0$, the matching equation \eqref{eq:inverse-problem} is equivalent to
\begin{align*}
 \hat{\calM}(U_0,V_0) =-\left(iR_1/p,\,R_0/(q\sigma)\right)/(\sigma R_2),
\end{align*}
where $(U_0,V_0)$ corresponds to $(u_0,v_0)$ under \eqref{eq:universal-variables}.
\end{lemma}

\begin{proof}
Substitution in \eqref{eq:inner-matrix} proves the two matrix identities. The spectral equations \eqref{eq:P} and their endpoint normalisations are then preserved by $\lambda\mapsto\sigma\lambda$. Uniqueness in Lemma~\ref{prop:direct-map} gives $\Psi_0(\lambda)=\hat\Psi_0(\sigma\lambda;\mathcal U)$ and $\Psi_\infty(\lambda)=\hat\Psi_\infty(\sigma\lambda;\mathcal U)$, hence the same relation for $\calF$. Since \eqref{eq:theta-basis} gives $\hat\Theta_j(\sigma\lambda)=\sigma^{2-j}\Theta_j(\lambda)$, comparison of theta coefficients proves \eqref{eq:universal-D}. Taking the defining ratios proves the remaining identities.
\end{proof}

The factorisation of $\hat{\mathcal{A}}$ also relates the three cyclic permutations of $\mathcal U$. Define cycle operator $\mathcal T\mathcal U=(1/(UV),U,V)$, so $\mathcal T^3=\mathrm{id}$. We proceed to deduce that all three coefficients $\hat{D}_j$ can be evaluated from one holomorphic function at $\mathcal U$, $\mathcal T\mathcal U$, and $\mathcal T^2\mathcal U$.

\begin{lemma}[Cyclic covariance]\label{prop:cyclic-D}
For every $(U,V)\in(\Cstar)^2$, the universal coefficient functions satisfy
\begin{align}
 \label{eq:cyclic-D} \hat D_0\circ\mathcal T=q\hat D_2/V, \quad \hat D_1\circ\mathcal T=\hat D_0/(p^2V), \quad \hat D_2\circ\mathcal T=\hat D_1/(pV).
\end{align}
\end{lemma}

\begin{proof}
Moving the rightmost factor of $\hat{\calA}$ in Lemma~\ref{lem:universal-normalisation} to the left gives
\begin{align*}
 \hat{\calA}(\lambda;\mathcal T\mathcal U) =B(q\lambda V)\hat{\calA}(\lambda/p;\mathcal U)B(\lambda V)^{-1}.
\end{align*}
Substitution of this identity in \eqref{eq:P} gives the transformations
\begin{align}
 \hat\Psi_0(\lambda;\mathcal T\mathcal U) &=B(\lambda V)\hat\Psi_0(\lambda/p;\mathcal U)i\sigma_3,\label{eq:cyclic-origin-transformation}\\
 \hat\Psi_\infty(\lambda;\mathcal T\mathcal U) &=i/(V\lambda)B(\lambda V)\hat\Psi_\infty(\lambda/p;\mathcal U).\notag
\end{align}
The right sides are holomorphic at their respective endpoints and have values $M$ and $e_2$; uniqueness in Lemma~\ref{prop:direct-map} therefore identifies them with the transformed solutions. Taking the first entry of their connection column gives $\hat\calF(\lambda;\mathcal T\mathcal U)=\hat\calF(\lambda/p;\mathcal U)/(V\lambda)$. Taking $a_0=a_1=p$, the theta shift identity gives
\begin{align*}
 \Theta_0(\lambda/p)/\lambda=\Theta_1(\lambda)/p^2,\quad \Theta_1(\lambda/p)/\lambda=\Theta_2(\lambda)/p,\quad \Theta_2(\lambda/p)/\lambda=q\Theta_0(\lambda),
\end{align*}
and then comparison of coefficients proves \eqref{eq:cyclic-D}.
\end{proof}

\subsection{The matrix product representation}

Normalisation and cyclic covariance reduce the $\Psi_0$ coefficients to a first-order vector recurrence, and the corresponding limiting product determines connection coefficients. Consider the component
\begin{align*}
 \psi(\lambda;\mathcal U):=(\hat\Psi_0)_{22}(\lambda;\mathcal U)=\sum_{n\ge0}\psi_n(\mathcal U)\lambda^n,
\end{align*}
and define
\begin{align*}
 \boldsymbol{\psi}_n=\begin{pmatrix}\psi_n\circ\mathcal T\\\psi_n\\\psi_n\circ\mathcal T^2\end{pmatrix}, \qquad T=\begin{pmatrix}0&0&1\\1&0&0\\0&1&0\end{pmatrix}, \qquad \mathcal U_d=\diag\mathcal U,
\end{align*}
giving $\boldsymbol{\psi}_n(\mathcal T\mathcal U)=T\boldsymbol{\psi}_n(\mathcal U)$ and $T^3=I$.

\begin{lemma}[Cyclic coefficient vector recurrence]\label{lem:normalised-recurrence}
Let $(U,V)\in(\Cstar)^2$. For all $n\ge1$ we have $\tilde{\boldsymbol{\psi}}_n=\mathcal B_n\tilde{\boldsymbol{\psi}}_{n-1}$ with $\tilde{\boldsymbol{\psi}}_0=(1,1,1)^{\mathsf T}$, where
\begin{align}
 \label{eq:matrix-product-factors} \tilde{\boldsymbol{\psi}}_n=(p^2;p^2)_np^{-n(n+3)/2}\boldsymbol{\psi}_n, \qquad \mathcal B_n=(1-p^{2n})(I-p^{2n}T^2)^{-1}T\mathcal U_d.
\end{align}
At $U=V=1$, $\tilde{\boldsymbol{\psi}}_n=\tilde{\boldsymbol{\psi}}_0$ for all $n\ge0$.
\end{lemma}

\begin{proof}
The first row of \eqref{eq:cyclic-origin-transformation}, evaluated at $\mathcal T^2\mathcal U$ and spectral argument $p\lambda$, gives $(\hat\Psi_0)_{12}(p\lambda;\mathcal U)=-i\psi(\lambda;\mathcal T^2\mathcal U)$. Substituting this identity into the second row at $\mathcal U$ and spectral argument $p^2\lambda$ gives
\begin{align*}
 \psi(p^2\lambda;\mathcal T\mathcal U) =\psi(\lambda;\mathcal T^2\mathcal U)-p^2\lambda V\psi(p\lambda;\mathcal U).
\end{align*}
For $n\ge1$, comparison of the coefficients of $\lambda^n$ yields
\begin{align*}
 \psi_n(\mathcal T^2\mathcal U)-p^{2n}\psi_n(\mathcal T\mathcal U) =p^{n+1}V\psi_{n-1}(\mathcal U).
\end{align*}
Applying this relation also at $\mathcal T\mathcal U$ and $\mathcal T^2\mathcal U$ gives
\begin{align*}
 (I-p^{2n}T^2)\boldsymbol\psi_n =p^{n+1}T\mathcal U_d\boldsymbol\psi_{n-1}.
\end{align*}
Since $T^3=I$ and $|p|<1$, the matrix $I-p^{2n}T^2$ is invertible. Rescaling by \eqref{eq:matrix-product-factors} proves the stated recurrence. The initial vector follows from $\hat\Psi_0(0)=M$. At $U=V=1$, $\mathcal U_d=I$ and $T\tilde{\boldsymbol\psi}_0=\tilde{\boldsymbol\psi}_0$, so $\mathcal B_n\tilde{\boldsymbol\psi}_0=\tilde{\boldsymbol\psi}_0$ and induction proves the final assertion.
\end{proof}

For the product limit, when it exists, write
\begin{align}
 \label{eq:connection-product} \mathcal L(\mathcal U):=\lim_{N\to\infty}\mathcal B_{3N}\cdots\mathcal B_1\quad\text{and}\quad \ell=(\ell_0,\ell_1,\ell_2)^{\mathsf T}:=\mathcal L(\mathcal U)(1,1,1)^{\mathsf T}.
\end{align}

Write $D_2^*=\hat D_2(1,1)$ for the value at the rational reference solution.

\begin{theorem}[Matrix-product limit]\label{prop:product-D}
For fixed $0<|p|<1$, the limit \eqref{eq:connection-product} exists locally normally on $(\Cstar)^2$, with error $\mathcal O(q^{2N})$ on compact subsets, and
\begin{align}
 \label{eq:product-determinant} \det\mathcal L=(p^2;p^2)_\infty^3/(p^6;p^6)_\infty\ne0.
\end{align}
The connection map is evaluated using
\begin{align}
 \label{eq:product-D} (\hat D_0,\hat D_1,\hat D_2) =D_2^*(qUV\ell_0,pV\ell_1,\ell_2),
\end{align}
where $D_2^*=(q^3;q^3)_\infty/(2(p^2;p^2)_\infty)$.
Moreover, there is a constant $c_1>0$ such that
\begin{align}
 \label{eq:product-growth} \|\mathcal L(\mathcal U)\| \le \exp\!\left\{c_1(1+|\log|U||+|\log|V||)^2\right\}, \qquad U,V\in\Cstar,
\end{align}
for the induced maximum matrix norm $\|\cdot\|$.
\end{theorem}

\begin{proof}
See Appendix~\ref{app:product-identification}.
\end{proof}

\section{Global inversion of the connection map}\label{sec:inverse}

Adopting projective coordinates, we use the matrix product of the preceding section to study the connection map. Theorem~\ref{thm:global-inner-inverse} proves that the projective connection map is biholomorphic onto its complex image. Corollary~\ref{cor:local-inner-inverse} gives the matching criterion and reconstructs the nonlinear asymptotic constants for $\boldsymbol a\in\mathcal X$.

\subsection{Global injectivity}\label{sec:global-jacobian}

To study the map globally, we use projective coordinates, allowing individual coefficients to vanish. Let $\hat{\boldsymbol D}=(\hat D_2,\hat D_1,\hat D_0)^{\mathsf T}$, and define
\begin{align*}
 \mathcal P:(\Cstar)^2&\to\mathbb P^2,\qquad (U,V)\mapsto[\hat D_2:\hat D_1:\hat D_0].
\end{align*}
The coefficients never vanish simultaneously, by Lemma~\ref{prop:direct-map}, so $\mathcal P$ is defined everywhere. Denote its image by $\Xi=\mathcal P((\Cstar)^2)$.

\begin{theorem}[Biholomorphic map]\label{thm:global-inner-inverse}
For fixed $0<|q|<1$ and $p^3=q$, the image $\Xi$ is open and $\mathcal P:(\Cstar)^2\to\Xi$ is biholomorphic.
\end{theorem}

\begin{proof}
See Appendix~\ref{app:global-jacobian}.
\end{proof}

Corollary~\ref{prop:global-Jacobian} gives an exact evaluation of the normalised Jacobian determinant.

\subsection{Inversion}
To apply the inverse to the reflection data, use the branch of $\sigma$ fixed in \eqref{eq:universal-variables} and define the projective \emph{reflection target}
\begin{align*}
 \mathcal P_R(\boldsymbol a)= \bigl[R_2:-iR_1/\sigma:-R_0/\sigma^{2}\bigr].
\end{align*}
These reflection data $(R_2,R_1,R_0)$ are evaluated explicitly in Corollary \ref{prop:reflection-coefficients}.

\begin{corollary}[General matching criterion]\label{cor:local-inner-inverse}
Equation~\eqref{eq:homogeneous-matching}, with the $D_j$ evaluated at $(u,v)$, has a solution $(u,v,d_0)\in(\Cstar)^3$ if and only if $\mathcal P_R(\boldsymbol a)\in\Xi$. Such a solution is unique and depends locally holomorphically on $\boldsymbol a$, obtained by
\begin{align}
 \label{eq:global-cycle-reconstruction} (U_0,V_0)=\mathcal P^{-1}(\mathcal P_R(\boldsymbol a)),\qquad u=(a_1\sigma/p)U_0,\qquad v=(p\sigma/a_0)V_0,
\end{align}
and $d_0=-D_j(u,v;\boldsymbol a)/(i^jR_j)$ for any $j$ with $R_j\ne0$.

For $\boldsymbol a\in\mathcal X$, this solution gives the nonlinear asymptotic constants $(u_0,v_0,d_0)$, which are holomorphic on $\mathcal X$.
\end{corollary}

\begin{proof}
The theta formulas in Corollary~\ref{prop:reflection-coefficients} show that $R_0,R_1,R_2$ are holomorphic in $\boldsymbol a$. For each fixed $\boldsymbol a$, the determinant formula in \cite[Section~3.2, property~(c.3)]{JoshiRoffelsenSymmetry} gives $\det\mathcal C(\cdot,i)\not\equiv0$, hence its second column is not identically zero and $(R_0,R_1,R_2)\ne0$. With the local holomorphic choice of $\sigma$, the target $\mathcal P_R$ is therefore holomorphic. By \eqref{eq:universal-D}, matching is equivalent to
\begin{align*}
 (\hat D_2,\hat D_1,\hat D_0) =d_0(R_2,-iR_1/\sigma,-R_0/\sigma^{2}).
\end{align*}
Theorem~\ref{thm:global-inner-inverse} gives a unique projective preimage precisely when $\mathcal P_R\in\Xi$; undoing \eqref{eq:universal-variables} gives \eqref{eq:global-cycle-reconstruction}. Since $\Xi$ is open and $\mathcal P^{-1}$ is holomorphic, these formulas give locally holomorphic $u,v$ near every solvable parameter point. Both coefficient triples are nonzero, so the proportionality factor $d_0$ is unique and nonzero. The stated quotient for $d_0$ is holomorphic on each chart $R_j\ne0$. These quotients agree on overlaps, including across $R_2=0$.

For $\boldsymbol a\in\mathcal X$, Theorem~\ref{prop:column-limit} makes the nonlinear constants a solution of the matching equations, so uniqueness identifies them with the reconstructed triple. Since $\mathcal X$ is open by Theorem~\ref{thm:positive-cycle}, the local holomorphic reconstructions give holomorphic functions $(u_0,v_0,d_0)$ on $\mathcal X$.
\end{proof}

\section{The positive image and symmetric connection formula}\label{sec:positive-connection}

For $0<p<1$, Theorem~\ref{thm:positive-image} determines the range of the connection map $\hat{\calM}$ on positive $U,V$. Theorem~\ref{thm:positive-connection} uses its inverse and the explicit reflection data to recover $(u_0,v_0)$ throughout $\mathcal S$; Corollary~\ref{cor:reflection-target-image} shows that $\boldsymbol a\mapsto(U_0,V_0)$ is a real analytic diffeomorphism.

\subsection{The cubic identity}
Introduce the normalised coefficient coordinates:
\begin{align*}
 (X,Y,Z)=(\hat D_2,\hat D_1/p,\hat D_0/q)/D_2^*.
\end{align*}
Thus $X=Y=Z=1$ at $U=V=1$, and \eqref{eq:cyclic-D} becomes
$(X,Y,Z)\circ\mathcal T=(Y,Z,X)/V$.
Define the cubic function
\begin{align*}
 E(X,Y,Z)=X^3+Y^3+Z^3-(3+\kappa)XYZ,\qquad \kappa=\frac{(p^2;p^2)_\infty^3}{p^2(p^{18};p^{18})_\infty^3}.
\end{align*}
In the original projective coordinates $\hat{\boldsymbol D}$, denote the $E=0$ algebraic curve by
\begin{align*}
 \Xi_0=\{[\xi_2:\xi_1:\xi_0]\in\mathbb P^2: E(\xi_2,\xi_1/p,\xi_0/q)=0\}.
\end{align*}

The basis \eqref{eq:theta-basis} specialised to $a_0=a_1=p$ gives the universal theta space $V_3(1/q^2)$; its projective coefficient triples represent nonzero functions up to multiplication by a constant.

\begin{lemma}[The excluded cubic]\label{lem:excluded-cubic}
The curve $\Xi_0$ is a smooth plane cubic. Its points parametrise exactly the nonzero functions in the universal theta space \eqref{eq:theta-decomposition}, up to scalar, with zeros at both $a$ and $-a$ for some $a\in\Cstar$. For any $U,V\in\Cstar$, the function $\hat{\calF}(\cdot;\mathcal U)$ has no such pair of zeros. Consequently $\Xi\subset\mathbb P^2\setminus \Xi_0$.
\end{lemma}

\begin{proof}
See Appendix~\ref{app:theta-curve}.
\end{proof}

\begin{lemma}[Cubic identity]\label{thm:cubic-identity}
For all $U,V\in\Cstar$,
\begin{align}
 \label{eq:cubic-identity} X^3+Y^3+Z^3-(3+\kappa)XYZ=-\kappa UV^2.
\end{align}
\end{lemma}

\begin{proof}
Lemma~\ref{lem:excluded-cubic} shows that $\mathcal E(U,V):=E(X(U,V),Y(U,V),Z(U,V))$ is nowhere zero. By \eqref{eq:product-D}, we have $(X,Y,Z)=(\ell_2,V\ell_1,UV\ell_0)$ with $\ell=\mathcal L(\mathcal U)(1,1,1)^{\mathsf T}$. Theorem~\ref{prop:product-D} then gives the growth hypothesis of Lemma~\ref{lem:zero-free-monomial} for $\mathcal E(U,V)$: monomial factors and finite cubic products are absorbed by increasing $c_1$. Since $E$ is symmetric and homogeneous of degree three, $(X,Y,Z)\circ\mathcal T=(Y,Z,X)/V$ gives $(E(X,Y,Z))\circ\mathcal T=E(X,Y,Z)/V^{3}$. Thus we obtain
\begin{align*}
 E(X,Y,Z)=E(1,1,1)UV^2=-\kappa UV^2.
\end{align*}
by Lemma~\ref{lem:zero-free-monomial} with $k=1$.
\end{proof}

\subsection{The positive real image}
For this subsection, take $0<p<1$, so $\kappa>0$. For $U,V>0$, the product representation \eqref{eq:product-D} makes the coefficients $\hat D_j$ positive, and Lemma~\ref{thm:cubic-identity} places their ratios $(r,s)=\hat{\calM}(U,V)=(Y/X,Z/X)$ in
\begin{align*}
 \Omega&:=\{(r,s)\in(0,\infty)^2:1+r^3+s^3<(3+\kappa)rs\}.
\end{align*}
We prove that the inequality defining $\Omega$ is also sufficient for solving $\hat{\calM}(U,V)=(r,s)$ with $U,V>0$. 

A sequence of positive input pairs $(U_n,V_n)$ is called an \emph{escaping sequence} iff $|\log U_n|+|\log V_n|\to\infty$; equivalently, the pairs eventually lie outside each compact subset of $(0,\infty)^2$.

\begin{theorem}[Positive real image and inverse]\label{thm:positive-image}
For $0<p<1$, the map $\hat{\calM}:(U,V)\mapsto(r,s)$ is a real analytic diffeomorphism from $(0,\infty)^2$ onto $\Omega$. Each target in $\Omega$ has exactly one preimage in $(\Cstar)^2$, which is positive. A sequence of positive input pairs $(U_n,V_n)$ is escaping if and only if the Euclidean distance of $\hat{\calM}(U_n,V_n)$ from $\partial\Omega$ tends to zero.
\end{theorem}

\begin{proof}
See Appendix~\ref{app:positive-image}.
\end{proof}

\subsection{The symmetric connection formula}
We now apply the inverse to the symmetric solution on $\mathcal S$. All square and cube roots in this subsection are positive real roots.

For $0<q<1$, $p=q^{1/3}>0$ and $\boldsymbol a\in\mathcal S$, take $\sigma=(a_0/a_1)^{1/3}$. Wherever $R_2\ne0$, the reflection data define the target
\begin{align}
 \label{eq:positive-reflection-target} r_R=-iR_1/(p\sigma R_2),\qquad s_R=-R_0/(q\sigma^2R_2).
\end{align}
The inverse problem to be solved is
\begin{align}
 \label{eq:positive-connection-inverse} \frac{\hat D_1(U_0,V_0)}{p\hat D_2(U_0,V_0)}=r_R,\qquad \frac{\hat D_0(U_0,V_0)}{q\hat D_2(U_0,V_0)}=s_R,
\end{align}
with the coefficients evaluated by the matrix product \eqref{eq:product-D}.

\begin{theorem}[Symmetric connection formula]\label{thm:positive-connection}
Let $\boldsymbol a\in\mathcal S$. Equation~\eqref{eq:positive-connection-inverse} has a unique positive solution $(U_0,V_0)$, and \eqref{eq:global-cycle-reconstruction} recovers $(u_0,v_0)$; the other phases follow from \eqref{eq:cycle-map}. For $j\in\{0,1,2\}$ the two ends of the nonlinear orbit obey, as $N\to\infty$,
\begin{align}
 (f_0,f_1,f_2)(i q^{3N+j}) &=-p^{2(3N+j)}\bigl\{(u_j,v_j,1/(u_jv_j))+\mathcal O(q^{2N})\bigr\},\notag\\
 (f_0,f_1,f_2)(i/q^{3N+j}) &=-p^{-2(3N+j)}\bigl\{(1/u_j,1/v_j,u_jv_j)+\mathcal O(q^{2N})\bigr\}. \label{eq:two-end-asymptotics}
\end{align}
The constants depend real analytically on the parameters, admit local holomorphic extensions, and the estimates are uniform on compact subsets of $\mathcal S$.

The weights $y_j$ in \eqref{eq:b-reconstruction} are defined and strictly positive throughout $\mathcal S$, with $b_2=\overline{b_1}$. Moreover, $b_1$ lies strictly inside the equilateral triangle with vertices $1/3$, $\omega/3$, and $\omega^2/3$.
\end{theorem}

\begin{proof}
The inclusion $\mathcal S\subset\mathcal X$ from Theorem~\ref{thm:positive-cycle} permits coefficient matching by Theorem~\ref{prop:column-limit}. Formula~\eqref{eq:product-D}, the lower bound \eqref{eq:positive-product-bound}, and $D_2^*>0$ give $\hat D_j>0$. Since $\sigma>0$, \eqref{eq:universal-D} and \eqref{eq:homogeneous-matching} imply $D_j>0$ and $R_j\ne0$. The actual pair therefore satisfies \eqref{eq:positive-connection-inverse} with target \eqref{eq:positive-reflection-target}, and Theorem~\ref{thm:positive-image} gives
\begin{align*}
 r_R>0,\qquad s_R>0,\qquad 1+r_R^3+s_R^3<(3+\kappa)r_Rs_R.
\end{align*}
Corollary~\ref{cor:local-inner-inverse} supplies uniqueness and local holomorphic dependence of the reconstructed $(u_0,v_0,d_0)$.

The gauge steps \eqref{eq:d-step} give $d(iq^{3N})=i(-i)^N|d(iq^{3N})|$, while $\mu_N=(-i)^N|\mu_N|$. Taking the nonzero limit in \eqref{eq:d-asymptotic} and using \eqref{eq:homogeneous-matching} gives
\begin{align*}
 d_0=\hat D_2(U_0,V_0)/R_2\in i(0,\infty),\qquad -iR_0>0,\quad R_1>0,\quad iR_2>0,
\end{align*}
with $R_2$ normalised by \eqref{eq:R-absolute}. Since $\gamma d_0>0$, formula~\eqref{eq:raw-weight-limits} gives $\mathcal Y_j\in-i(0,\infty)$: their sum is nonzero, and \eqref{eq:b-reconstruction} yields the positive normalised weights and $b_2=\overline{b_1}$. Since $\sum_jy_j=1$, the identity $b_1=(y_0+\omega^2y_1+\omega y_2)/3$ places $b_1$ strictly inside the stated triangle.

Multiplying \eqref{eq:positive-cycle-rate} by $\epsilon(iq^m)^2=-p^{2m}$ proves the first line of \eqref{eq:two-end-asymptotics}; reflection and componentwise reciprocation prove the second. Corollary~\ref{cor:local-inner-inverse} gives holomorphy on the open set $\mathcal X\supset\mathcal S$; the phase and weight formulas therefore give real analyticity on $\mathcal S$ and local holomorphic extensions. On compact subsets, the cycle coordinates stay bounded away from zero, so reciprocation preserves the uniform error in \eqref{eq:positive-cycle-rate}.
\end{proof}

\begin{corollary}[Diffeomorphism chain]\label{cor:reflection-target-image}
For $0<q<1$, the maps
\begin{align*}
 \mathcal S\xrightarrow{\ \boldsymbol a\mapsto(r_R,s_R)\ }\Omega \xrightarrow{\ \hat{\calM}^{-1}\ }(0,\infty)^2
\end{align*}
are real analytic diffeomorphisms, with composition $\boldsymbol a\mapsto(U_0,V_0)$ given by \eqref{eq:global-cycle-reconstruction}.
\end{corollary}

\begin{proof}
Lemma~\ref{lem:reflection-target-map} gives the first diffeomorphism, and Theorem~\ref{thm:positive-image} gives the second. The reconstruction in Theorem~\ref{thm:positive-connection} identifies their composition with $\boldsymbol a\mapsto(U_0,V_0)$.
\end{proof}

\begin{remark}[A resonant boundary example]\label{rem:boundary-meaning}
Fix $q<a_1<1$ and let $a_0\uparrow1$ within $\mathcal S$. Lemma~\ref{lem:reflection-target-map} places the limiting reflection target on $\partial\Omega$, so Theorem~\ref{thm:positive-image} gives $|\log U_0|+|\log V_0|\to\infty$. At $a_0=1$, the recurrence \eqref{eq:qpiv} preserves $f_0\equiv-1$ from the symmetric initial values. Thus, the interior decay $f_0(iq^{3N})\to0$ is not uniform as this boundary is approached. This is also a resonant parameter value, $a_0=1\in q^{\Z}$, outside the nonresonance hypotheses of \cite{JoshiRoffelsenRHP}.
\end{remark}

\section*{Summary}
We have used isomonodromic deformation to determine the leading asymptotic constants of the symmetric \(q\)-Painlevé IV solution with \(f_k(i)=-1\). For admissible parameters, convergence of the rescaled spectral solutions gives the matching relation
\[
D_j(u_0,v_0;\boldsymbol a)=-d_0i^jR_j,\qquad j=0,1,2.
\]
The explicitly known reflection coefficients \(R_j\) therefore determine the nonlinear asymptotic constants through the connection map of the limiting linear equation.

We reduced the limiting connection coefficients to a convergent matrix product. For \(0<|q|<1\), the resulting projective map \(\mathcal P\) is biholomorphic onto its complex image \(\Xi\). Thus the matching equations have a unique solution precisely when the reflection target belongs to \(\Xi\). For \(0<q<1\), we determine the positive real image explicitly:
\[
\Omega=\{(r,s)\in(0,\infty)^2:1+r^3+s^3<(3+\kappa)rs\}.
\]

Throughout \(\mathcal S\), the reflection targets lie in \(\Omega\), and unique inversion recovers the genuine nonlinear asymptotic constants as $t\to0$; symmetry supplies those at infinity. Moreover, the maps
\[
\mathcal S\longrightarrow\Omega
\xrightarrow{\;\hat{\mathcal M}^{-1}\;}(0,\infty)^2
\]
are real analytic diffeomorphisms. Consequently, the rescaled constants \((U_0,V_0)\) parametrise the entire positive quadrant exactly once as the equation parameters $\boldsymbol{a}$ vary over \(\mathcal S\).

\printbibliography

\appendix
\markboth{\MakeUppercase{\shortauthors}}{\shorttitle}
\section{Theta identities and reflection targets}\label{app:theta-matching}

\subsection{Theta products and reflection coefficients}\label{app:reflection-dissection}

\begin{lemma}[Double and triple theta-product identities]\label{lem:theta-dissection}
Let $0<|q|<1$ and $a,b,c,z\in\Cstar$. The double-product identity is
\begin{align}
 \label{eq:theta-double-product} \begin{aligned} \frac{(q;q)_\infty^2}{(q^2;q^2)_\infty^2}\theta_q(az)\theta_q(bz) ={}&\theta_{q^2}(-qa/b)\theta_{q^2}(-abz^2)-bz\theta_{q^2}(-a/b)\theta_{q^2}(-qabz^2). \end{aligned}
\end{align}
With $j\in\{0,1,2\}$ define
\begin{align*}
 \vartheta_j=&\theta_{q^2}(-aq/b)\theta_{q^6}(-abq^{3-2j}/c^2)+(b/c)q^{1-j}\theta_{q^2}(-a/b)\theta_{q^6}(-abq^{6-2j}/c^2),\\
 \delta=&(q;q)_\infty^3\bigl\{(q^2;q^2)_\infty(q^3;q^3)_\infty(q^6;q^6)_\infty\bigr\}^{-1}.
\end{align*}
Then the triple-product identity is
\begin{align}
 \label{eq:theta-dissection} \delta\theta_q(az)\theta_q(bz)\theta_q(cz) =\sum_{j=0}^2(-c)^jq^{j(j-1)/2}\vartheta_j z^j\theta_{q^3}(q^jabc z^3).
\end{align}
\end{lemma}

\begin{proof}
Both sides of \eqref{eq:theta-double-product} satisfy $F(qz)=F(z)/(abz^2)$, so it suffices to compare their Laurent coefficients of degrees zero and one. For $j=0,1$, Jacobi's triple-product identity \eqref{eq:jacobi-triple-product} gives
\begin{align*}
 [z^j]\{\theta_q(az)\theta_q(bz)\}&=\frac{(-b)^j}{(q;q)_\infty^2} \sum_{m\in\Z}q^{m^2-jm}(a/b)^m=\frac{(-b)^j(-q;q)_\infty}{(q;q)_\infty} \theta_{q^2}(-q^{1-j}a/b).
\end{align*}
Multiplying by the prefactor in \eqref{eq:theta-double-product} yields the corresponding coefficients on the right-hand side.

For \eqref{eq:theta-dissection}, both sides satisfy $F(qz)=-F(z)/(abc z^3)$, so only degrees $j\in\{0,1,2\}$ need to be compared. Apply \eqref{eq:theta-double-product} to the first two factors and multiply by $\theta_q(cz)$. In the first term, the indices contributing to degree $j$ are $2m$ and $j-2m$; in the second, they are $2m+1$ and $j-2m-1$. The two remaining Jacobi sums give
\begin{align*}
 [z^j]\{\theta_q(az)\theta_q(bz)\theta_q(cz)\} =(-c)^jq^{j(j-1)/2}(q^2;q^2)_\infty(q^6;q^6)_\infty\vartheta_j/(q;q)_\infty^3.
\end{align*}
Multiplication by $\delta$ leaves the factor $1/(q^3;q^3)_\infty$, the constant Laurent coefficient of the theta factor on the right of \eqref{eq:theta-dissection}. All series converge absolutely on compact subsets of $\Cstar$, justifying the coefficient products and reindexing.
\end{proof}

\begin{corollary}[Evaluation of the reflection coefficients]\label{prop:reflection-coefficients} Set
\begin{align}
 \label{eq:reflection-products} \begin{aligned} \tau_j={}&a_1\theta_{q^2}(-a_0a_1) \theta_{q^6}(-a_0q^{4-2j}/a_1)\\ &+(-1)^{j-1}q^{2-j}\theta_{q^2}(a_0a_1/q) \theta_{q^6}(a_0q^{7-2j}/a_1),\qquad j\in\{1,2,3\}. \end{aligned}
\end{align}
With $\delta$ as in Lemma \ref{lem:theta-dissection}, the coefficients $R_j=R(q^ji)$ are then given by
\begin{align}
 \label{eq:R-absolute} (R_2,-iR_1,-R_0) =-\frac{i(-q^2;q^2)_\infty^3}{2a_1\delta(-q;q)_\infty^6} (\tau_1,q\tau_2,q^3\tau_3).
\end{align}
\end{corollary}

\begin{proof}
Specialising \cite[Theorem~4.1]{JoshiRoffelsenSymmetry} to our particular choice of symmetric initial conditions gives, at $z=-i\lambda$,
\begin{align*}
 \mathcal C_2(-i\lambda,i)=&\frac{i(-q^2;q^2)_\infty^3}{4(-q;q)_\infty^6}\bigl\{ \theta_q(a_0\lambda)\theta_q(-q\lambda/a_1)\theta_q(q\lambda)-\theta_q(a_0\lambda)\theta_q(q\lambda/a_1)\theta_q(-q\lambda)\\
 &\qquad\quad-\theta_q(-a_0\lambda)\theta_q(-q\lambda/a_1)\theta_q(-q\lambda)-\theta_q(-a_0\lambda)\theta_q(q\lambda/a_1)\theta_q(q\lambda)\bigr\}.
\end{align*}
Applying \eqref{eq:theta-dissection} to the four products in $\mathcal C_2(-i\lambda,i)$, then using the theta shift identity and \eqref{eq:reflection-products}, gives
\begin{align*}
 \mathcal C_2(-i\lambda,i)= -\frac{i(-q^2;q^2)_\infty^3}{2a_1\delta(-q;q)_\infty^6} \bigl(\tau_1\Theta_2(\lambda)+q\tau_2\Theta_1(\lambda)+q^3\tau_3\Theta_0(\lambda)\bigr).
\end{align*}
Comparison of theta coefficients in \eqref{eq:full-C2} proves \eqref{eq:R-absolute}.
\end{proof}

\subsection{Proof of Lemma~\ref{lem:excluded-cubic}}\label{app:theta-curve}

\begin{proof}
Let $a_0=a_1=p$ and employ the rescaled basis $\tilde\Theta_j=p^{j(j+1)/2}\hat\Theta_{2-j}$ for $j\in\{0,1,2\}$, so now $\hat\calF=D_2^*(X\tilde\Theta_0+Y\tilde\Theta_1+Z\tilde\Theta_2)$. We first determine which projective coefficient points $[X:Y:Z]$ in the full space $V_3(1/q^2)$ represent functions vanishing at both $a$ and $-a$ for some $a\in\Cstar$.

Fix $a\in\Cstar$. If a nonzero $F\in V_3(1/q^2)$ vanishes at $\pm a$, its shift law propagates these zeros along $\pm aq^{\Z}$. Division by $\theta_{q^2}(\lambda^2/a^2)$ therefore leaves a holomorphic member of $V_1(-1/(q^2a^2))$, which is one-dimensional by Section~\ref{sec:notation}. Thus, these functions are precisely the nonzero scalar multiples of
\begin{align}
 \label{eq:opposite-zero-function} F_a(\lambda)=\theta_q(\lambda/a)\theta_q(-\lambda/a)\theta_q(q^2a^2\lambda).
\end{align}
It follows that the map from $a\in\Cstar/\{\pm q^m:m\in\Z\}$ to the projective coefficients $[X:Y:Z]$ of $F_a$ is injective; we write these coefficients as $[\varphi_0(a):\varphi_1(a):\varphi_2(a)]$.

Applying \eqref{eq:theta-dissection} to the three factors in \eqref{eq:opposite-zero-function} eliminates the second term of $\vartheta_j$ because $\theta_{q^2}(1)=0$. Since $\tilde\Theta_j=p^{j(j+1)/2}\lambda^j\theta_{q^3}(-q^{j+2}\lambda^3)$, the coefficients in this basis, apart from the common nonzero factor $\theta_{q^2}(q)/\delta$, are
\begin{align*}
 (-q^2a^2)^jq^{j(j-1)/2}p^{-j(j+1)/2}\theta_{q^6}(q^{-1-2j}a^{-6}),\qquad j\in\{0,1,2\}.
\end{align*}
Using $q=p^3$ and $\theta_{q^6}(z)=\theta_{q^6}(q^6/z)$, and multiplying all three coefficients by $(q^6;q^6)_\infty$, gives the representatives below, whose series form follows from \eqref{eq:jacobi-triple-product}:
\begin{align}\label{eq:theta-curve-parametrisation}
 \varphi_j(a)&=(-1)^jp^{j^2+4j}a^{2j}(q^6;q^6)_\infty\theta_{q^{6}}(q^{7+2j}a^6)=\sum_{m\in\Z}p^{(3m+j)^2}(-p^4a^2)^{3m+j}.
\end{align}

The series gives $\varphi_j(pa)=-1/(p^{5}a^{2})\varphi_{j+1}(a)$, with indices modulo three. Both $\sum\varphi_j(a)^3$ and $\prod\varphi_j(a)$ have only powers of $a^6$ and acquire the multiplier $-1/(q^{5}a^{6})$ under $a\mapsto pa$; as functions of $a^6$, they therefore belong to the one-dimensional space $V_1(-1/q^{5})$ with base $q^2$. Hence, for a constant $c$,
\begin{align}\label{eq:theta-curve-cubic}
 \varphi_0(a)^3+\varphi_1(a)^3+\varphi_2(a)^3=c\varphi_0(a)\varphi_1(a)\varphi_2(a).
\end{align}

To evaluate $c$, set $\alpha=\varphi_0(i/p^2)$ and $\beta=\varphi_1(i/p^2)=\varphi_2(i/p^2)$. At this argument $-p^4a^2=1$, and \eqref{eq:jacobi-triple-product} gives
\begin{align*}
 \alpha+2\beta=(p^2;p^2)_\infty\theta_{p^2}(-p),\quad \alpha-\beta=(p^2;p^2)_\infty\theta_{p^2}(-\omega p)=(p^2;p^2)_\infty\theta_{p^2}(-\omega^2p).
\end{align*}
The product definition of $\theta_q$ gives $\prod_{j=0}^2\theta_{p^2}(-\omega^jp)=\theta_{p^6}(-p^3)$. Multiplying the expression for $\alpha+2\beta$ and the two expressions for $\alpha-\beta$ therefore gives
\begin{align*}
 (\alpha-\beta)^2(\alpha+2\beta)=(p^2;p^2)_\infty^3\theta_{p^6}(-p^3).
\end{align*}
On the other hand, \eqref{eq:theta-curve-parametrisation} at $a=i/p^2$ gives
\begin{align*}
 \alpha=(p^{18};p^{18})_\infty\theta_{p^{18}}(-p^9),\qquad \beta=p(p^{18};p^{18})_\infty\theta_{p^{18}}(-p^3).
\end{align*}
Splitting the defining products according to the exponent modulo three gives $\theta_{p^6}(z)=\prod_{j=0}^2\theta_{p^{18}}(p^{6j}z)$. Using $\theta_{p^{18}}(-p^{15})=\theta_{p^{18}}(-p^3)$ we have
\begin{align*}
 \alpha\beta^2=p^2(p^{18};p^{18})_\infty^3\theta_{p^6}(-p^3)\ne0.
\end{align*}
Evaluating \eqref{eq:theta-curve-cubic} at $a=i/p^2$ gives $\alpha^3+2\beta^3=c\alpha\beta^2$, and hence
\begin{align*}
 c-3=(\alpha-\beta)^2(\alpha+2\beta)/(\alpha\beta^2)=\frac{(p^2;p^2)_\infty^3}{p^2(p^{18};p^{18})_\infty^3}=\kappa.
\end{align*}
If $c^3=27$, the polynomial $X^3+Y^3+Z^3-cXYZ$ factors into three linear forms. Substituting $(\varphi_0,\varphi_1,\varphi_2)$ in this factorisation and using \eqref{eq:theta-curve-cubic} would make their product identically zero. One linear form would therefore vanish identically, contradicting the linear independence of the $\varphi_j$, whose Laurent powers $a^{2j+6m}$ lie in distinct residue classes in \eqref{eq:theta-curve-parametrisation}; thus $c^3\ne27$. A singular projective point of the cubic would satisfy
\begin{align*}
 3X^2=cYZ,\qquad 3Y^2=cXZ,\qquad 3Z^2=cXY.
\end{align*}
These equations force $XYZ\ne0$ and then $c^3=27$, a contradiction. Hence the cubic is smooth.

The coefficient map $a\mapsto[\varphi_0(a):\varphi_1(a):\varphi_2(a)]$ is nonconstant and holomorphic on the compact quotient $\Cstar/\{\pm q^m:m\in\Z\}$, so its image is open and closed in the connected smooth cubic and hence covers the entire cubic. Returning to the original coefficient coordinates gives $[\varphi_0(a):p\varphi_1(a):q\varphi_2(a)]$, which parametrises exactly $\Xi_0$.

Finally, if $\hat\calF(a;\mathcal U)=\hat\calF(-a;\mathcal U)=0$, the connection identity \eqref{eq:F-connection} gives $\hat\Psi_\infty(a;\mathcal U)=\boldsymbol0$, contrary to Lemma~\ref{prop:direct-map}. Thus the connection coefficient points avoid $\Xi_0$, proving $\Xi\subset\mathbb P^2\setminus\Xi_0$.
\end{proof}

\subsection{The reflection-target map}\label{app:reflection-image}

\begin{lemma}[Reflection-target diffeomorphism]\label{lem:reflection-target-map}
For $0<q<1$, with positive cube roots, the theta formulas \eqref{eq:reflection-products}--\eqref{eq:R-absolute} define a real analytic diffeomorphism
\begin{align*}
 \mathcal S\longrightarrow\Omega,\qquad \boldsymbol a\longmapsto(r_R,s_R).
\end{align*}
It extends to a homeomorphism $\overline{\mathcal S}\to\overline\Omega$.
\end{lemma}

\begin{proof}
Theorem~\ref{thm:positive-connection} and its proof show that the reflection target is a real analytic map from $\mathcal S$ into $\Omega$. For $(r,s)\in\Omega$, define the normalised theta combination
\begin{align*}
 F(\lambda;r,s)=\hat\Theta_2(\lambda)+pr\hat\Theta_1(\lambda)+qs\hat\Theta_0(\lambda).
\end{align*}
When $(r,s)=\hat{\calM}(\mathcal U)$, this is $\hat\calF(\lambda;\mathcal U)/\hat D_2(\mathcal U)$. At the reflection target, write $F(\lambda)=F(\lambda;r_R,s_R)$. Equations~\eqref{eq:full-C2} and \eqref{eq:positive-reflection-target} then give $F(\lambda)=\mathcal C_2(z,i)/R_2$.

Set $\lambda_0=\sigma/a_0$, $\lambda_1=\sigma a_1/q$ and $\lambda_2=\sigma/q$. The reflection symmetry $\mathcal C_1(z,i)=-i\mathcal C_2(-z,i)$ and the determinant formula \cite[Theorem~4.1 and Section~3.2, property~(c.3)]{JoshiRoffelsenSymmetry} give
\begin{align}
 \label{eq:reflection-determinant} F(\lambda)^2+F(-\lambda)^2=i\det\mathcal C(-i\lambda/\sigma,i)/R_2^2 \ \propto\ \prod_{j=0}^2\theta_{q^2}(-\lambda^2/\lambda_j^2),
\end{align}
with a nonzero proportionality constant independent of $\lambda$. Thus $\lambda_j>0$ specify the zero orbits $\lambda=\pm i\lambda_jq^m$, $m\in\Z$, of this determinant combination. The target $(r_R,s_R)$ therefore determines the unordered classes $\lambda_jq^{\Z}$, counted with multiplicity. In $\mathcal S$, the representatives satisfy
\begin{align}
 \label{eq:reflection-zero-lifts} 0<\lambda_0<\lambda_1<\lambda_2<\lambda_0/q,\qquad \lambda_0\lambda_1\lambda_2=1/q^{2}.
\end{align}
The ordering and product in \eqref{eq:reflection-zero-lifts} select unique representatives, even with weak inequalities on the boundary.

The parameters are therefore recovered uniquely by
\begin{align*}
 a_0=q\lambda_2/\lambda_0,\qquad a_1=\lambda_1/\lambda_2,\qquad a_2=\lambda_0/\lambda_1.
\end{align*}
In the interior, the zeros $i\lambda_j$ in \eqref{eq:reflection-determinant} are simple and distinct modulo $q^{\Z}$, by \eqref{eq:reflection-zero-lifts}. Applying the holomorphic implicit function theorem to $F(\lambda;r,s)^2+F(-\lambda;r,s)^2$ continues these zeros as $i\lambda_j(r,s)$ near $(r_R,s_R)$. Substitution into the displayed formulas for $(a_0,a_1)$ gives a local holomorphic left inverse of the reflection-target map $\boldsymbol a\mapsto(r_R,s_R)$. Differentiating this left-inverse identity shows that the reflection-target Jacobian is nonsingular.

The explicit factorisation of $\mathcal C(z,i)$ in \cite[Eq.~(4.13) and Proposition~4.5]{JoshiRoffelsenSymmetry} extends to $\overline{\mathcal S}$, where $\det\mathcal C(\cdot,i)$ remains a nonzero theta product. Reflection symmetry therefore prevents $\mathcal C_2(\cdot,i)$ from vanishing identically, and the projective coefficient point of $\mathcal C_2$ extends continuously to the boundary. By Theorem~\ref{thm:positive-image}, $\overline\Omega$ is compact in the positive affine chart; since interior targets lie in $\Omega$, this extension defines a continuous map $\overline{\mathcal S}\to\overline\Omega$, with $R_2\ne0$ throughout.

At the determinant zeros, the reflection coordinates in \cite[Theorem~4.1]{JoshiRoffelsenSymmetry} give
\begin{align*}
 F(i\lambda_j)=(-1)^jiF(-i\lambda_j),\qquad j\in\{0,1,2\}.
\end{align*}
These identities persist by continuity on the boundary. At $a_2=1$, $\lambda_0=\lambda_1$, so the identities for $j=0,1$ force $F(i\lambda_0)=F(-i\lambda_0)=0$. Similarly, at $a_1=1$, $\lambda_1=\lambda_2$ and the identities for $j=1,2$ give $F(i\lambda_1)=F(-i\lambda_1)=0$. At $a_0=1$, $\lambda_2=\lambda_0/q$; the shift law $F(q\lambda)=F(\lambda)/(q^2\lambda^3)$ changes the $j=2$ identity to $F(i\lambda_0)=-iF(-i\lambda_0)$. Together with the $j=0$ identity, this gives $F(i\lambda_0)=F(-i\lambda_0)=0$. Thus, every boundary target represents a function that vanishes at both $a$ and $-a$ for some $a\in\Cstar$. Lemma~\ref{lem:excluded-cubic} places these targets on $\Xi_0$, hence on $\partial\Omega$.

The continuous extension has compact image, and boundary points map to $\partial\Omega$. The image of $\mathcal S$ is therefore relatively closed in $\Omega$, and it is open by the local analytic inverse. The connectedness of $\Omega$ implies surjectivity. The reconstruction from \eqref{eq:reflection-zero-lifts} is also unique on the boundary, proving injectivity on the closure. The local analytic inverses give the claimed diffeomorphism. Compactness and interior surjectivity make the extension a continuous bijection $\overline{\mathcal S}\to\overline\Omega$, hence a homeomorphism.
\end{proof}

\section{Nonlinear asymptotics and connection map proofs}\label{app:inverse-supplement}

\subsection{Admissible parameters}\label{app:admissible-parameters}

\begin{proof}[Proof of Theorem~\ref{thm:positive-cycle}]
Write $\boldsymbol h=(h_0,h_1)$. At $\epsilon=0$, the one-step map \eqref{eq:normalised-step} reduces to \eqref{eq:cycle-map}, whose third iterate is the identity. Hence the three-step map $S_N(\boldsymbol a,\boldsymbol h)$ starting at $t=iq^{3N}$ satisfies
\begin{align*}
 \|S_N(\boldsymbol a,\boldsymbol h)-\boldsymbol h\|\le c_1|q|^{2N}
\end{align*}
uniformly on compact subsets of $(\Cstar)^4$ for sufficiently large $N$. All three constituent steps are holomorphic there, with finite nonzero coordinates and nonzero $H_k$, because the limiting one-step map preserves $(\Cstar)^2$ and $H_k\to1$ uniformly.

Fix $\boldsymbol a^\circ\in\mathcal X$. Choose concentric polydiscs about $(u_0(\boldsymbol a^\circ),v_0(\boldsymbol a^\circ))$, with the closed inner polydisc contained in the outer one and the closed outer polydisc contained in $(\Cstar)^2$. The bound for $S_N-\boldsymbol h$ holds uniformly on the outer polydisc and a parameter neighbourhood of $\boldsymbol a^\circ$. Choose $N_0$ so that $\boldsymbol h(iq^{3N_0};\boldsymbol a^\circ)$ lies in the inner polydisc and $\sum_{N\ge N_0}c_1|q|^{2N}$ is smaller than the distance between the polydisc boundaries.

The finite initial orbit is holomorphic near $\boldsymbol a^\circ$ by admissibility. Shrinking the parameter neighbourhood preserves its nonvanishing conditions and places $\boldsymbol h(iq^{3N_0};\boldsymbol a)$ in the inner polydisc. Summing the increments then keeps every later zero-phase iterate in the outer polydisc and proves uniform convergence to a finite nonzero limit. The one-step maps give the other two phase limits. Nonresonance also persists after shrinking, since $\{\pm q^m:m\in\Z\}$ has no accumulation point in $\Cstar$. Thus $\mathcal X$ is open.

Summing the bound for $S_N-\boldsymbol h$ from $N$ to infinity gives \eqref{eq:positive-cycle-rate} locally uniformly in $\mathcal X$, first for $(h_0,h_1)$ in phase zero and then for all components and phases by \eqref{eq:normalised-step} and $h_0h_1h_2=1$. A finite covering gives uniformity on each compact subset of $\mathcal X$.

It remains to prove $\mathcal S\subset\mathcal X$ when $0<p<1$. Fix $\boldsymbol a\in\mathcal S$ and set $\xi_k=-a_kf_k$, so $H_k=1-\xi_k+\xi_k\xi_{k+1}$ and $\xi_k(t_0)=a_k$. The recurrence gives
\begin{align}
 \label{eq:Identity1} 1-\xi_k(t_{m+1})/a_k^2 =(1-\xi_k(t_m))H_{k+1}(t_m)/H_k(t_m).
\end{align}
If every $\xi_k(t_m)$ lies in $(0,1)$, then $1-\xi_k(t_m)<H_k(t_m)<1$; positivity of the recurrence and \eqref{eq:Identity1} give $0<\xi_k(t_{m+1})<a_k^2<1$. Induction therefore ensures that the forward orbit remains finite and nonzero, with $H_k(t_m)>0$. Multiplying \eqref{eq:Identity1} over $k$ gives
\begin{align}
 \label{eq:positive-invariants} \prod_{k=0}^2(1-\xi_k(t_{m+1})/a_k^2) =\prod_{k=0}^2(1-\xi_k(t_m)).
\end{align}

Let $\mathcal H_m=-\sum_k\log(1-\xi_k(t_m))$ and $\eta=\max_k a_k^2<1$. The convexity inequality $-\log(1-az)\le-a\log(1-z)$, $0<a,z<1$, and \eqref{eq:positive-invariants} give
\begin{align*}
 \mathcal H_{m+1} \le-\eta\sum_k\log(1-\xi_k(t_{m+1})/a_k^2) =\eta\mathcal H_m.
\end{align*}
Thus $|\log H_k(t_m)|\le\mathcal H_m\le\eta^m\mathcal H_0$. Multiplying three steps of \eqref{eq:normalised-step} cancels their constant factors because $p^3=a_0a_1a_2$, and yields
\begin{align*}
 \log h_k(t_{m+3})-\log h_k(t_m)=\mathcal O(\eta^m).
\end{align*}
These increments are summable in each phase, so the logarithms have finite limits and all phase limits of $h_k$ are strictly positive. Finally, $q<a_k<1$ implies nonresonance. Hence $\boldsymbol a\in\mathcal X$, and the general estimate already proved supplies \eqref{eq:positive-cycle-rate} on $\mathcal S$.
\end{proof}

\subsection{The matrix product and its growth}\label{app:product-identification}

\begin{proof}[Proof of Theorem~\ref{prop:product-D}]
\emph{Convergence and growth.} Use the induced maximum matrix norm and write $\mathcal L_N=\mathcal B_{3N}\cdots\mathcal B_1$ with $\mathcal L_0=I$. Equation~\eqref{eq:matrix-product-factors} gives $\mathcal B_n=(T+\mathcal O(p^{2n}))\mathcal U_d$. Since $(T\mathcal U_d)^3=I$, expanding each three-factor block gives
\begin{align*}
 \|\mathcal B_{3k}\mathcal B_{3k-1}\mathcal B_{3k-2}-I\| \le c_1\|\mathcal U_d\|^3|p|^{6k-4},\qquad k\ge1,
\end{align*}
where $c_1>0$ depends only on $p$. Consequently,
\begin{align*}
 \|\mathcal L_N\| \le\prod_{k\ge1}(1+c_1\|\mathcal U_d\|^3|p|^{6k-4}).
\end{align*}
Since $\|\mathcal U_d\|=\max\{|U|,|V|,1/|UV|\}\ge1$, let $k_0\ge1$ be the smallest integer such that $\|\mathcal U_d\|^3|p|^{6k_0}\le1$. Then
\begin{align*}
 k_0-1\le-\log\|\mathcal U_d\|/(2\log|p|).
\end{align*}
For the first $k_0-1$ factors, use $|p|^{6k-4}\le1$; for the tail, use $\log(1+x)\le x$. Thus
\begin{align*}
 \sum_{k=1}^{k_0-1}\log\bigl(1+c_1\|\mathcal U_d\|^3|p|^{6k-4}\bigr) &\le(k_0-1)\bigl(\log(1+c_1)+3\log\|\mathcal U_d\|\bigr),\\
 (1-|p|^6)\sum_{k=k_0}^{\infty}\log\bigl(1+c_1\|\mathcal U_d\|^3|p|^{6k-4}\bigr) &\le c_1\|\mathcal U_d\|^3|p|^{6k_0-4} \le c_1/|p|^{4}.
\end{align*}
Combining these estimates and increasing $c_1$ gives an upper bound $c_1(1+\log\|\mathcal U_d\|)^2$ for the logarithm of this infinite product. Since $\log\|\mathcal U_d\|\le|\log|U||+|\log|V||$, this proves \eqref{eq:product-growth} with $\mathcal L_N$ in place of $\mathcal L$, uniformly in $N$.

Fix a compact parameter set $K\subset(\Cstar)^2$; constants in the remaining estimates may also depend on $K$. The bound \eqref{eq:product-growth}, already proved for $\mathcal L_N$, is uniform on $K$. For $N'>N$, summing successive increments gives
\begin{align*}
 \mathcal L_{N'}-\mathcal L_N =\sum_{k=N+1}^{N'} (\mathcal B_{3k}\mathcal B_{3k-1}\mathcal B_{3k-2}-I)\mathcal L_{k-1}.
\end{align*}
The three-factor estimate therefore gives, for some $c_2>0$,
\begin{align*}
 \|\mathcal L_{N'}-\mathcal L_N\| \le c_2\sum_{k=N+1}^{N'}|q|^{2k} \le c_2|q|^{2N+2}/(1-|q|^2).
\end{align*}
This proves local normal convergence to $\mathcal L$ with error $\mathcal O(q^{2N})$; the limit also inherits \eqref{eq:product-growth}. Multiplying $\det\mathcal B_n=(1-p^{2n})^3/(1-p^{6n})$ over $1\le n\le3N$ and taking the limit proves \eqref{eq:product-determinant}; in particular, $\ell\ne0$. The remaining phases satisfy
\begin{align}
 \label{eq:product-phase-limits} \tilde{\boldsymbol{\psi}}_{3N+j}\longrightarrow(T\mathcal U_d)^j\ell, \qquad j\in\{0,1,2\},
\end{align}
locally uniformly, so $\tilde{\boldsymbol{\psi}}_n$ is bounded on compact parameter sets, uniformly in $n$.

\emph{Identification of the connection coefficients.} Let $\hat{\calF}_n=[\lambda^n]\hat{\calF}$ denote the Laurent coefficients of the scalar connection function. We recover them from the column coefficients $\hat\Psi_0^{(n)},\hat\Psi_\infty^{(m)}$ of $\hat\Psi_0e_2,\hat\Psi_\infty$ in \eqref{eq:direct-series}, then extract the theta coefficients $\hat D_j$ in \eqref{eq:theta-decomposition}. As in Lemma~\ref{lem:normalised-recurrence}, the first row of \eqref{eq:cyclic-origin-transformation} gives
\begin{align*}
    e_1^{\mathsf T}\hat\Psi_0^{(n)}=-(i/p^{n})\psi_n\circ\mathcal T^2.    
\end{align*}
Indexing the entries of the three-component vector $\tilde{\boldsymbol\psi}_n$ by $0,1,2$, this yields
\begin{align}
 \label{eq:origin-product-coefficients} \hat\Psi_0^{(n)} =\frac{1}{(p^2;p^2)_n}p^{n(n+1)/2} \begin{pmatrix}-i(\tilde{\boldsymbol{\psi}}_n)_2\\ p^n(\tilde{\boldsymbol{\psi}}_n)_1\end{pmatrix}.
\end{align}
By \eqref{eq:F-connection} and $\det\hat\Psi_0=2i$, Cramer's rule and the normal convergence in Lemma~\ref{prop:direct-map} give
\begin{align*}
 \hat\calF_n=\frac1{2i}\sum_{m\ge0} \det\left[\hat\Psi_\infty^{(m)},\hat\Psi_0^{(n+m)}\right],\qquad n\ge0.
\end{align*}
Since $\hat\Psi_\infty^{(0)}=e_2$, after multiplying the above identity by $2(p^2;p^2)_\infty p^{-n(n+1)/2}$, the $m=0$ term becomes $(p^2;p^2)_\infty(p^2;p^2)_n^{-1}(\tilde{\boldsymbol\psi}_n)_2$. For $m\ge1$, formula~\eqref{eq:origin-product-coefficients}, boundedness of $\tilde{\boldsymbol\psi}_n$, and the coefficient bound \eqref{eq:direct-coefficient-bound} bound the remaining rescaled sum in modulus by
\begin{align*}
 c_1\sum_{m\ge1}c_2^m|p|^{nm+m(m+1)/2} \le c_1|p|^n\sum_{m\ge1}c_2^m|p|^{m(m+1)/2}.
\end{align*}
The last series converges, and $(p^2;p^2)_\infty/(p^2;p^2)_n=1+\mathcal O(p^{2n})$. Consequently,
\begin{align}
 \label{eq:coefficient-transfer} 2(p^2;p^2)_\infty p^{-n(n+1)/2}\hat\calF_n =(\tilde{\boldsymbol\psi}_n)_2+\mathcal O(p^n), \qquad n\to\infty,
\end{align}
locally uniformly in the parameters.

For $n=3N+j$, the theta basis \eqref{eq:theta-basis} gives
\begin{align*}
 (q^3;q^3)_\infty\hat\calF_n=\hat D_{2-j} p^{(n(n+1)-j(j+1))/2},\qquad j\in\{0,1,2\}.
\end{align*}
The corresponding limits on the right of \eqref{eq:coefficient-transfer} are $\ell_2,V\ell_1,UV\ell_0$, by \eqref{eq:product-phase-limits}. Hence
\begin{align*}
 (\hat D_0,\hat D_1,\hat D_2) =\frac{(q^3;q^3)_\infty}{2(p^2;p^2)_\infty} (qUV\ell_0,pV\ell_1,\ell_2).
\end{align*}
At $U=V=1$, every $\mathcal B_n$ fixes $(1,1,1)^{\mathsf T}$, so $\ell=(1,1,1)^{\mathsf T}$. This identifies the prefactor as $D_2^*$ and proves \eqref{eq:product-D} with its stated normalisation.
\end{proof}

\begin{lemma}[Zero-free functions with cyclic covariance]\label{lem:zero-free-monomial}
Let $k\in\Z$, and let $f$ be a nowhere-zero holomorphic function on $(\Cstar)^2$ such that, for some $c_1>0$,
\begin{align*}
 |f(U,V)|\le\exp\!\left(c_1[1+|\log|U||+|\log|V||]^2\right), \qquad f\circ\mathcal T=f/V^{3k}.
\end{align*}
Then $f(U,V)=f(1,1)U^kV^{2k}$.
\end{lemma}

\begin{proof}
Fix $V$. The zero-free entire function $z\mapsto f(\e^z,V)$ has an entire logarithm $g(z)$, with $\operatorname{Re}g(z)\le c_1(1+|z|)^2$ for a constant $c_1$ depending on $V$. The Borel--Carath\'eodory inequality followed by Cauchy's estimates shows that $g$ is a polynomial of degree at most two. Periodicity of $\e^{g(z)}$ under $z\mapsto z+2\pi i$ forces the quadratic coefficient to vanish and the linear coefficient to be an integer. Thus $f(U,V)=c(V)U^{m(V)}$. The integer $m(V)$, equivalently the winding number on a $U$-circle, is constant on the connected $V$-domain. Applying the same argument to the zero-free function $c(V)=f(1,V)$ gives $c(V)=cV^n$.

Substitute $f=cU^mV^n$ into the cyclic relation. Since $\mathcal T(U,V)=(1/(UV),U)$, comparison of powers gives $n-m=m$ and $-m=n-3k$, hence $m=k$ and $n=2k$. Evaluation at $(1,1)$ gives $c=f(1,1)$.
\end{proof}

\subsection{Global injectivity and the Jacobian}\label{app:global-jacobian}

\begin{proof}[Proof of Theorem~\ref{thm:global-inner-inverse}]
We prove injectivity of $\mathcal P$. All spectral objects in this proof are evaluated at $\epsilon=0$ and $a_0=a_1=a_2=p$; we suppress hats. Untilded and tilded objects are evaluated at $(U,V)$ and $(\tilde U,\tilde V)$, respectively. Suppose these input pairs have proportional coefficient triples, $\tilde{\boldsymbol D}=c\boldsymbol D$ with $c\ne0$. The common theta basis and \eqref{eq:F-connection} give $\tilde\Psi_\infty=cJ\Psi_\infty$, where
\begin{align*}
 J=\tilde\Psi_0\Psi_0^{-1},\qquad J(0)=I,\qquad \det J=1,\qquad J(q\lambda)\calA(\lambda)=\tilde{\calA}(\lambda)J(\lambda).
\end{align*}
The matrix $J$ is entire. We show that it is bounded at infinity, so Liouville's theorem forces $J=I$.

Complete the column $\Psi_\infty$ to a basis near infinity:
\begin{align*}
 K(\lambda)= \begin{pmatrix}1/(e_2^{\mathsf T}\Psi_\infty(\lambda))&e_1^{\mathsf T}\Psi_\infty(\lambda)\\0&e_2^{\mathsf T}\Psi_\infty(\lambda)\end{pmatrix} =I+\mathcal O(1/\lambda).
\end{align*}
Since $\Psi_\infty\to e_2$, $K$ is holomorphic outside a sufficiently large disc and $\det K=1$. Define $\tilde K$ from $\tilde\Psi_\infty$ by the same formula. For sufficiently large $|\lambda|$ we define
\begin{align*}
 L(\lambda):=K(q\lambda)^{-1}\calA(\lambda)K(\lambda) =\begin{pmatrix}1/(iq^2\lambda^3)&0\\ L_{21}(\lambda)&iq^2\lambda^3\end{pmatrix}, \qquad L_{21}(\lambda)=\mathcal O(\lambda^3).
\end{align*}
Define $\tilde L$ by the same formula with $\tilde{\calA},\tilde K$. Equation~\eqref{eq:P} gives the second column $L(\lambda)e_2=iq^2\lambda^3e_2$, the determinant $\det\calA=1$ fixes its first diagonal entry, and the cubic degree of $\calA$ bounds its lower-left entry.

Likewise, $\tilde\Psi_\infty=cJ\Psi_\infty$ and $\det J=1$ fix the second column and determinant of the comparison matrix:
\begin{align*}
 M:=\tilde{K}^{-1}JK =\begin{pmatrix}c&0\\M_{21}&1/c\end{pmatrix}.
\end{align*}
It remains to bound $M_{21}$. The lower-left entry of $M(q\lambda)L=\tilde{L}M$ gives
\begin{align}
 \label{eq:exterior-positive-slope} M_{21}(q\lambda)=-q^4\lambda^6M_{21}(\lambda) +iq^2\lambda^3(c\tilde{L}_{21}-L_{21}/c).
\end{align}
Since $L_{21},\tilde L_{21}=\mathcal O(\lambda^3)$, rearranging \eqref{eq:exterior-positive-slope} gives, for sufficiently large $\lambda$,
\begin{align*}
 |M_{21}(\lambda)| \le |q|^{-4}|\lambda|^{-6}|M_{21}(q\lambda)|+c_1 \le\tfrac12|M_{21}(q\lambda)|+c_1.
\end{align*}
Iterate until $q^n\lambda$ lies in a fixed exterior annulus, where holomorphy bounds the terminal value. The accumulated forcing is at most $2c_1$, so $M_{21}$ is bounded at infinity. Consequently, $J=\tilde KMK^{-1}$ is bounded there as well.

It follows that $J=I$, and $\tilde\Psi_\infty=c\Psi_\infty$ with $\Psi_\infty,\tilde\Psi_\infty\to e_2$ gives $c=1$. The identity $J(q\lambda)\calA=\tilde{\calA}J$ now gives $\tilde{\calA}=\calA$. The entries $\calA_{11}=ip^2U\lambda$ and $\calA_{12}=-1-qUV\lambda^2$ recover $U,V$ uniquely, proving injectivity.

Osgood's theorem for injective holomorphic mappings \cite[Chapter~5, Theorem~5]{Narasimhan1971}, applied in local coordinates, implies that a holomorphic injection between complex manifolds of the same dimension is biholomorphic onto its open image. Applying it to $\mathcal P:(\Cstar)^2\to\mathbb P^2$ shows that $\Xi$ is open and $\mathcal P:(\Cstar)^2\to\Xi$ is biholomorphic.
\end{proof}

We introduce the normalised determinant of the projective Jacobian:
\begin{align}
 \label{eq:projective-Jacobian} (D_2^*)^3UV^2\mathcal J(\mathcal U):= \frac{1}{p^4} \det\bigl[\hat{\boldsymbol D},\,U\partial_U\hat{\boldsymbol D},\,V\partial_V\hat{\boldsymbol D}\bigr]=\hat D_2^3\det\frac{\partial\hat{\calM}}{\partial(\log U,\log V)}.
\end{align}
The last equality holds on the chart $\hat D_2\ne0$. The next result evaluates $\mathcal J$.

\begin{corollary}[Jacobian determinant]\label{prop:global-Jacobian}
For fixed $0<|q|<1$ and $p^3=q$,
\begin{align*}
 \mathcal J(\mathcal U)=-(p^2;p^2)_\infty^3/(p^6;p^6)_\infty, \qquad U,V\in\Cstar.
\end{align*}
\end{corollary}

\begin{proof}
The determinant $\mathcal J$ is holomorphic and vanishes precisely at critical points of $\mathcal P$; Theorem~\ref{thm:global-inner-inverse} therefore makes it nowhere zero. Theorem~\ref{prop:product-D} gives a bound of the form \eqref{eq:product-growth} for each $|\hat D_j|$, absorbing the monomial factors by increasing $c_1$. Cauchy estimates on fixed-radius polydiscs in $(\log U,\log V)$ give the same form of bound for $U\partial_U\hat D_j$ and $V\partial_V\hat D_j$. Substitution in \eqref{eq:projective-Jacobian} and division by $(D_2^*)^3UV^2$ give the growth hypothesis of Lemma~\ref{lem:zero-free-monomial} for $\mathcal J$. To check its cyclic covariance, use \eqref{eq:cyclic-D}:
\begin{align*}
 \hat{\boldsymbol D}\circ\mathcal T =(1/V)\diag(1/p,1/p^2,q)\,T^2\hat{\boldsymbol D}.
\end{align*}
The constant matrix in this covariance identity has determinant one, as does $\mathcal T$ in logarithmic coordinates $x=(\log U,\log V)$, where $x\mapsto(-x_1-x_2,x_1)$. Differentiating the common scalar $1/V$ adds multiples of the first determinant column and hence does not contribute. The three-column determinant in \eqref{eq:projective-Jacobian} transforms by $1/V^{3}$, exactly as $UV^2$. Consequently $\mathcal J\circ\mathcal T=\mathcal J$. Lemma~\ref{lem:zero-free-monomial}, with $k=0$, gives $\mathcal J(\mathcal U)=\mathcal J(1,1)$.

At $U=V=1$, $(D_2^*)^3UV^2/\hat D_2^3=1$ and $\hat{\calM}=(1,1)$. Thus \eqref{eq:projective-Jacobian} identifies $\mathcal J(1,1)$ with the reference Jacobian determinant computed from the coefficient recurrence in Lemma~\ref{prop:reference-modes}, proving the stated value.
\end{proof}

\subsection{The positive real image}\label{app:positive-image}

\begin{proof}[Proof of Theorem~\ref{thm:positive-image}]
In target logarithms $r=\e^\alpha,s=\e^\beta$, the domain is
\begin{align*}
 \e^{-\alpha-\beta}+\e^{2\alpha-\beta} +\e^{2\beta-\alpha}<3+\kappa.
\end{align*}
The exponential sum is convex and equals $3$ at $(\alpha,\beta)=(0,0)$. Since its three terms have product one, a bound on their sum bounds each term above and away from zero, and hence bounds $\alpha,\beta$. Thus, for $\kappa>0$, the logarithmic domain is nonempty, bounded and convex; consequently $\Omega$ is connected and has compact closure in the positive chart.

The product factors from \eqref{eq:connection-product} satisfy the entrywise inequality
\begin{align*}
 (1+p^{2n}+p^{4n})\mathcal B_n=(T+p^{2n}I+p^{4n}T^2)\,\mathcal U_d \ge T\mathcal U_d.
\end{align*}
Multiplication preserves this inequality for nonnegative matrices. Since $(T\mathcal U_d)^3=I$, taking products through $n=3N$, applying them to $(1,1,1)^{\mathsf T}$, and passing to the limit gives
\begin{align}
 \label{eq:positive-product-bound} \ell_j\ge c_1:=\prod_{n\ge1}1/(1+p^{2n}+p^{4n})=(p^2;p^2)_\infty/(p^6;p^6)_\infty>0.
\end{align}
Thus $(X,Y,Z)=(\ell_2,V\ell_1,UV\ell_0)$ is positive, and \eqref{eq:cubic-identity} places its ratios in $\Omega$.

We next prove that $\hat{\calM}:(0,\infty)^2\to\Omega$ is proper: the preimage of every compact set $K\subset\Omega$ is compact. Fix such a set $K$ and put $\Sigma=X+Y+Z$. Equations~\eqref{eq:positive-product-bound} and~\eqref{eq:cubic-identity} give
\begin{align}
 \label{eq:positive-gap} \Sigma\ge c_1(1+V+UV),\qquad \frac{(3+\kappa)rs-1-r^3-s^3}{(1+r+s)^3} =\frac{\kappa UV^2}{\Sigma^3}>0.
\end{align}
If $\hat{\calM}(U,V)\in K$, the quotient on the left of \eqref{eq:positive-gap} is bounded away from zero. Hence
\begin{align*}
 (UV^2)^{-1/3}+(V/U)^{1/3}+(U^2V)^{1/3} =(1+V+UV)(UV^2)^{-1/3}\le c_K.
\end{align*}
These three positive terms again have a product of one, so each is bounded above and away from zero. Their successive ratios are $V$ and $U$, which therefore remain in a compact subset of $(0,\infty)^2$. Continuity makes the preimage of $K$ closed there, proving properness.

Theorem~\ref{thm:global-inner-inverse} makes the image open, and properness makes it relatively closed in $\Omega$. Connectedness therefore gives surjectivity. The same theorem ensures uniqueness even among complex preimages and a real-analytic inverse.

The homeomorphism $\hat{\calM}$ and its inverse preserve compact sets. Thus $(U_n,V_n)$ leaves every compact subset of $(0,\infty)^2$ if and only if its image leaves every compact subset of $\Omega$. Since $\overline\Omega$ is compact, the latter is equivalent to the Euclidean distance from $\partial\Omega$ tending to zero. Surjectivity also makes every boundary point a limit of images.
\end{proof}

\section{Analysis near the rational reference solution}\label{app:rational-reference}

Theorem~\ref{thm:positive-cycle} gives a neighbourhood of the rational reference $\boldsymbol a^*=(p,p)$ contained in $\mathcal X$. Corollary~\ref{cor:local-inner-inverse} therefore makes the nonlinear asymptotic constants holomorphic near $\boldsymbol a^*$. A superscript $*$ denotes evaluation at the reference solution.

\subsection{Exact connection data at the rational reference}\label{sec:rational-connection}

\begin{corollary}[Connection data at the rational reference]\label{prop:exact-base}
For $0<|p|<1$, at the rational reference \eqref{eq:rational-point},
\begin{align}
 \label{eq:exact-D} \calF^*(\lambda)=\theta_p(-\lambda)/(2\lambda(-p;p)_\infty).
\end{align}
Moreover, $\calM(1,1;\boldsymbol a^*)=(1,1)$, $b_1^*=b_2^*=0$, and $d_0^*=i(-p;p^2)_\infty$.
\end{corollary}

\begin{proof}
Theorem~\ref{prop:product-D} gives $(D_0^*,D_1^*,D_2^*)=D_2^*(q,p,1)$, hence $\calM(1,1;\boldsymbol a^*)=(1,1)$. Substitution in \eqref{eq:theta-decomposition} gives
\begin{align*}
 \calF^*(\lambda)=\frac{1}{2(p^2;p^2)_\infty} \sum_{n\in\Z}p^{n(n+1)/2}\lambda^n.
\end{align*}
Equation~\eqref{eq:jacobi-triple-product} and $(p;p)_\infty(-p;p)_\infty=(p^2;p^2)_\infty$ prove \eqref{eq:exact-D}. With $u_0=v_0=1$, matching \eqref{eq:homogeneous-matching} and the weights \eqref{eq:raw-weight-limits} give $\mathcal Y_j=\gamma p^2D_2^*\ne0$ for every $j$. Thus $y_j=1/3$ and $b_1^*=b_2^*=0$.

At the reference, \eqref{eq:d-step} reduces to $d(t_{m+1})/d(t_m)=(1-p\epsilon(t_m)^2)/\epsilon(t_m)$. Iteration gives $d(iq^{3N})=i(-p;p^2)_{3N}\mu_N$, so \eqref{eq:d-asymptotic} gives $d_0^*=i(-p;p^2)_\infty$.
\end{proof}

\subsection{The Jacobian at the rational reference}\label{app:reference-Jacobian}

Near $(U,V)=(1,1)$, let $x=(\log U,\log V)$ and define $\hat{\mathcal N}(x)=\log\hat{\calM}(\e^{x_1},\e^{x_2})$ with $\hat{\mathcal N}(0)=0$. Write $\hat{\mathcal N}_x$ for its Jacobian; at $x=0$, this also equals the Jacobian of $\hat{\calM}$ with respect to $(U,V)$. Define constants
\begin{align*}
 \nu_j=(p^2;p^2)_\infty(\omega^jp^2;p^2)_\infty/(\omega^{2j}p^2;p^2)_\infty^2,\qquad j\in\{1,2\}.
\end{align*}

\begin{lemma}[Jacobian at the rational reference]\label{prop:reference-modes}
For $0<|p|<1$,
\begin{align}
 \label{eq:Jacobian-modes} \hat{\mathcal N}_x(0)\binom{\omega^j}{1} =\nu_j\binom{1}{1+\omega^j},\qquad j\in\{1,2\}.
\end{align}
Consequently,
\begin{align*}
 \det\hat{\mathcal N}_x(0)=-\nu_1\nu_2 =-(p^2;p^2)_\infty^3/(p^6;p^6)_\infty\ne0.
\end{align*}
\end{lemma}

\begin{proof}
Fix $j\in\{1,2\}$, let $w=\omega^j$, and denote the derivative $\partial=(w\partial_{x_1}+\partial_{x_2})|_{x=0}$. Then $\partial\mathcal U_d=\diag(w,1,w^2)$. Since $(w,1,w^2)^{\mathsf T}$ is an eigenvector of $T$ with eigenvalue $w$, differentiating Lemma~\ref{lem:normalised-recurrence} at $\tilde{\boldsymbol\psi}_n^*=(1,1,1)^{\mathsf T}$ gives
\begin{align*}
 \partial\tilde{\boldsymbol\psi}_n =c_n(w,1,w^2)^{\mathsf T},\qquad c_n=\frac{w(1-p^{2n})}{1-w^2p^{2n}}(c_{n-1}+1),\qquad c_0=0.
\end{align*}
Subtracting $w/(1-w)$ from $c_n$ leaves the inhomogeneous term $p^{2n}/(1-w^2p^{2n})$; iteration yields
\begin{align}
 \label{eq:mode-finite-sum} c_n=\frac{w}{1-w} +\frac{w^n(p^2;p^2)_n}{(1-w^2)(w^2p^2;p^2)_n} \sum_{k=0}^n\frac{(w^2;p^2)_k}{(p^2;p^2)_k}(w^2p^2)^k.
\end{align}
To differentiate $\ell=\lim_{N\to\infty}\tilde{\boldsymbol\psi}_{3N}$, take $n=3N$ in \eqref{eq:mode-finite-sum}. The summands in \eqref{eq:mode-finite-sum} are $\mathcal O(p^{2k})$, and the finite products in its prefactor have nonzero limits. The $q$-binomial theorem \eqref{eq:q-binomial}, with base $p^2$, parameter $w^2$ and argument $w^2p^2$, gives
\begin{align*}
 c_\infty:=\lim_{N\to\infty}c_{3N} =w/(1-w)+\nu_j/(1-w^2).
\end{align*}

Local normal convergence in Theorem~\ref{prop:product-D} gives $\partial\ell=c_\infty(w,1,w^2)^{\mathsf T}$. Substituting in \eqref{eq:product-D}, including its factors $V$ and $UV$, yields
\begin{align*}
 \partial\log\hat D_2=w^2c_\infty,\quad \partial\log\hat D_1=1+c_\infty,\quad \partial\log\hat D_0=1+w+wc_\infty.
\end{align*}
Taking the derivatives of the defining ratios for $\hat{\calM}$ proves \eqref{eq:Jacobian-modes}.

The input and output bases in \eqref{eq:Jacobian-modes} have determinants $\omega-\omega^2$ and $\omega^2-\omega$, hence $\det\hat{\mathcal N}_x(0)=-\nu_1\nu_2$. Multiplying $(1-z)(1-\omega z)(1-\omega^2z)=1-z^3$ over $z=p^{2n}$, $n\ge1$, gives
\begin{align*}
 \nu_1\nu_2 &=\frac{(p^2;p^2)_\infty^2}{(\omega p^2;p^2)_\infty(\omega^2p^2;p^2)_\infty} =(p^2;p^2)_\infty^3/(p^6;p^6)_\infty\ne0.\qedhere
\end{align*}
\end{proof}

\subsection{First-order variation of the asymptotic constants}\label{app:first-order-cycle}

Fix $0<|p|<1$ and a parameter direction $(\beta_0,\beta_1)\in\CC^2$. Set $\beta_2=-\beta_0-\beta_1$ and vary the parameters along
\begin{align}
 \label{eq:parameter-path} a_k(\eta)=p\e^{\eta\beta_k},\qquad k\in\{0,1,2\}.
\end{align}
With $\sigma(\eta)=\e^{\eta(\beta_0-\beta_1)/3}$, define
\begin{align*}
 \binom{r_1}{r_2} =\left.\frac{d}{d\eta}\binom{ \log\bigl(-iR_1/(p\sigma R_2)\bigr)}{ \log\bigl(-R_0/(q\sigma^2R_2)\bigr)}\right|_{\eta=0},
\end{align*}
where $R_j$ is evaluated at $\boldsymbol a(\eta)$ and the logarithms vanish at $\eta=0$. Thus $r_1,r_2$ are the directional derivatives of the logarithmic reflection target, determined by \eqref{eq:reflection-products}--\eqref{eq:R-absolute}. Set
\begin{align}
 \label{eq:first-order-cycle-coefficient} \mathcal Z= \frac13\binom{\beta_0+2\beta_1}{-2\beta_0-\beta_1} +\sum_{j=1}^2\frac{\omega^j-1}{3\nu_j} (\omega^{2j}r_1+\omega^jr_2)\binom{\omega^j}{1}.
\end{align}

\begin{corollary}[First-order expansion]\label{cor:first-order-cycle}
Along \eqref{eq:parameter-path}, the nonlinear asymptotic constants satisfy
\begin{align*}
 \binom{u_0(\boldsymbol a(\eta))}{v_0(\boldsymbol a(\eta))} =\binom11+\eta\mathcal Z+\mathcal O(\eta^2),\qquad \eta\to0,
\end{align*}
uniformly for bounded parameter directions at fixed $p$.
\end{corollary}

\begin{proof}
Corollary~\ref{cor:local-inner-inverse} gives the holomorphic matching relation near $\boldsymbol a^*$. For $x(\eta)=(\log U_0,\log V_0)$, differentiation at $\eta=0$ yields
\begin{align*}
 \hat{\mathcal N}_x(0)x'(0)=(r_1,r_2)^{\mathsf T}.
\end{align*}
Inverting \eqref{eq:Jacobian-modes} gives $x'(0)$ as the sum in \eqref{eq:first-order-cycle-coefficient}. The logarithmic derivatives of the prefactors in \eqref{eq:global-cycle-reconstruction} supply the remaining vector in \eqref{eq:first-order-cycle-coefficient}. Since $u_0(\boldsymbol a^*)=v_0(\boldsymbol a^*)=1$, their ordinary derivatives equal $\mathcal Z$. Holomorphy in a fixed neighbourhood of \(\boldsymbol a^*\), with \(p\) fixed, yields the uniform Taylor remainder.
\end{proof}

\end{document}